\documentclass[10pt,conference]{IEEEtran}

\usepackage{svg} 
\usepackage{iftex}
\usepackage{tikzit/tikzit}

\tikzstyle{none-small}=[fill=none, draw=none, shape=circle, tikzit category=misc, tikzit shape=circle, tikzit fill=none, font={\footnotesize}]
\tikzstyle{none-small-gray}=[fill=none, draw=none, shape=circle, text=gray, tikzit category=misc, tikzit shape=circle, tikzit fill=none, font={\footnotesize}]
\tikzstyle{gate}=[shape=rectangle, text height=1ex, text depth=0.25ex, yshift=0.5mm, fill=white, draw=black, minimum height=3mm, yshift=-0.5mm, minimum width=3mm, font={\footnotesize}, tikzit category=circuit]
\tikzstyle{meter}=[shape=rectangle, text height=1ex, text depth=0.25ex, yshift=0.5mm, fill=white, draw=black, minimum height=3mm, yshift=-0.5mm, minimum width=3mm, font={\footnotesize}, tikzit category=circuit, text width=4.5mm, label={{[shift={(-0.05,-0.49)}]\metersymb}}]
\tikzstyle{big gate}=[shape=rectangle, text height=1.7ex, text depth=0.25ex, yshift=0.5mm, fill=white, draw=black, minimum height=3mm, yshift=-0.5mm, minimum width=5mm, font={\footnotesize}, tikzit category=circuit]
\tikzstyle{long gate}=[shape=rectangle, text height=1ex, text depth=0.25ex, yshift=0.5mm, fill=white, draw=black, minimum height=3mm, yshift=-0.5mm, minimum width=5mm, font={\footnotesize}, tikzit category=circuit]
\tikzstyle{Z dot}=[inner sep=0mm, minimum size=2mm, shape=circle, draw=black, fill={rgb,255: red,221; green,255; blue,221}, tikzit category=zx]
\tikzstyle{Z phase dot}=[minimum size=5mm, font={\footnotesize\boldmath}, shape=rectangle, rounded corners=2mm, inner sep=1mm, outer sep=-2mm, scale=0.8, tikzit shape=circle, draw=black, fill={rgb,255: red,221; green,255; blue,221}, tikzit draw=blue, tikzit category=zx]
\tikzstyle{X dot}=[Z dot, shape=circle, draw=black, fill={rgb,255: red,255; green,136; blue,136}, tikzit category=zx]
\tikzstyle{X phase dot}=[Z phase dot, tikzit shape=circle, tikzit draw=blue, fill={rgb,255: red,255; green,136; blue,136}, font={\footnotesize\boldmath}, tikzit category=zx]
\tikzstyle{hadamard}=[fill=yellow, draw=black, shape=rectangle, inner sep=0.6mm, minimum height=1.5mm, minimum width=1.5mm, tikzit category=zx]
\tikzstyle{paulibox}=[fill={rgb,255: red,221; green,221; blue,255}, draw=black, shape=rectangle, inner sep=0.6mm, minimum height=5mm, minimum width=5mm, font={\footnotesize}, text height=1.5ex, text depth=0.25ex, tikzit category=zx]
\tikzstyle{vertex}=[inner sep=0mm, minimum size=1mm, shape=circle, draw=black, fill=black, tikzit category=misc]
\tikzstyle{vertex set}=[inner sep=0mm, minimum size=1mm, shape=circle, draw=black, fill=white, font={\footnotesize\boldmath}, tikzit category=misc]
\tikzstyle{small black dot}=[fill=black, draw=black, shape=circle, inner sep=0pt, minimum width=1.2mm, tikzit category=circuit]
\tikzstyle{cnot ctrl}=[fill=black, draw=black, shape=circle, inner sep=0pt, minimum width=1.2mm, tikzit category=circuit]
\tikzstyle{cnot targ}=[fill=white, draw=white, shape=circle, tikzit category=circuit, label={center:$\oplus$}, inner sep=0pt, minimum width=2.1mm, tikzit fill={rgb,255: red,102; green,204; blue,255}, tikzit draw=black]
\tikzstyle{ket}=[fill=white, draw=black, shape=regular polygon, regular polygon sides=3, regular polygon rotate=-30, scale=0.7, inner sep=1pt, tikzit category=circuit, tikzit shape=rectangle, tikzit fill=green]
\tikzstyle{bra}=[fill=white, draw=black, shape=regular polygon, regular polygon sides=3, regular polygon rotate=30, scale=0.7, inner sep=1pt, tikzit category=circuit, tikzit shape=rectangle, tikzit fill=red]
\tikzstyle{scalar}=[shape=rectangle, text height=1.5ex, text depth=0.25ex, yshift=0.5mm, fill=white, draw=black, minimum height=5mm, yshift=-0.5mm, minimum width=5mm, font={\normalsize}]
\tikzstyle{clabel}=[fill=white, draw=none, shape=rectangle, tikzit fill={rgb,255: red,56; green,255; blue,242}, font={\footnotesize}, inner sep=1pt, tikzit category=labels]
\tikzstyle{empty diagram}=[draw={gray!40!white}, dashed, shape=rectangle, minimum width=1cm, minimum height=1cm, tikzit category=misc]
\tikzstyle{cluster small}=[minimum size=4mm, fill=none, thick, draw={rgb,255: red,0; green,128; blue,128}, shape=circle, tikzit category=zx, tikzit shape=circle, minimum size=1.5mm, inner sep=0.3mm, tikzit fill=white, tikzit draw={rgb,255: red,0; green,128; blue,128}, font={\footnotesize}]
\tikzstyle{cluster}=[fill=none, thick, draw={rgb,255: red,0; green,128; blue,128}, shape=circle, tikzit category=misc, tikzit shape=circle, minimum size=3.5mm, inner sep=0pt, tikzit fill=white, tikzit draw={rgb,255: red,0; green,128; blue,128}, font={\footnotesize}]
\tikzstyle{cluster big}=[fill=none, thick, draw={rgb,255: red,0; green,128; blue,128}, shape=circle, tikzit category=misc, tikzit shape=circle, minimum size=4.5mm, text width=2mm, inner sep=0pt, tikzit fill=white, tikzit draw={rgb,255: red,0; green,128; blue,128}, font={\footnotesize}]
\tikzstyle{Cluster dot}=[Z dot, shape=circle, draw=black, fill={rgb,255: red,190; green,0; blue,0}, tikzit category=zx]
\tikzstyle{Cluster opaque1 dot}=[Z dot, opacity=0.6, shape=circle, draw=black, fill={rgb,255: red,190; green,0; blue,0}, tikzit category=zx]
\tikzstyle{Cluster opaque2 dot}=[Z dot, opacity=0.8, shape=circle, draw=black, fill={rgb,255: red,190; green,0; blue,0}, tikzit category=zx]
\tikzstyle{Blue dot}=[Z dot, shape=circle, draw=black, fill={rgb,255: red,51; green,153; blue,255}, tikzit category=zx]

\tikzstyle{white dot}=[inner sep=0mm, minimum size=2mm, shape=circle, draw={rgb,255: red,0; green,128; blue,128}, fill=none, tikzit category=zx]
\tikzstyle{white box}=[fill=white, shape=rectangle, inner sep=0.6mm, minimum height=1.5mm, minimum width=1.5mm, draw={rgb,255: red,0; green,128; blue,128}, fill=none, tikzit category=zx]
\tikzstyle{white phase}=[minimum size=5mm, font={\footnotesize\boldmath}, shape=rectangle, rounded corners=2mm, inner sep=1mm, outer sep=-2mm, scale=0.8, tikzit shape=circle, draw={rgb,255: red,0; green,128; blue,128}, fill=white, tikzit category=zx]

\tikzstyle{PhMBQC X}=[minimum size=5mm, font={\footnotesize\boldmath}, shape=rectangle, rounded corners=2mm, inner sep=1mm, outer sep=-2mm, scale=0.8, tikzit shape=circle, draw=black, fill={rgb,255: red,78; green,146; blue,202}, tikzit draw=blue, tikzit category=zx]
\tikzstyle{PhMBQC Y}=[minimum size=5mm, font={\footnotesize\boldmath}, shape=rectangle, rounded corners=2mm, inner sep=1mm, outer sep=-2mm, scale=0.8, tikzit shape=circle, draw=black, fill={rgb,255: red,255; green,255; blue,51}, tikzit draw=blue, tikzit category=zx]
\tikzstyle{PhMBQC Z}=[minimum size=5mm, font={\footnotesize\boldmath}, shape=rectangle, rounded corners=2mm, inner sep=1mm, outer sep=-2mm, scale=0.8, tikzit shape=circle, draw=black, fill={rgb,255: red,235; green,71; blue,74}, tikzit draw=blue, tikzit category=zx]
\tikzstyle{PhMBQC XY}=[minimum size=5mm, font={\footnotesize\boldmath}, shape=rectangle, rounded corners=2mm, inner sep=1mm, outer sep=-2mm, scale=0.8, tikzit shape=circle, draw=black, fill={rgb,255: red,96; green,187; blue,93}, tikzit draw=blue, tikzit category=zx]
\tikzstyle{PhMBQC XZ}=[minimum size=5mm, font={\footnotesize\boldmath}, shape=rectangle, rounded corners=2mm, inner sep=1mm, outer sep=-2mm, scale=0.8, tikzit shape=circle, draw=black, fill={rgb,255: red,170; green,100; blue,180}, tikzit draw=blue, tikzit category=zx]
\tikzstyle{PhMBQC YZ}=[minimum size=5mm, font={\footnotesize\boldmath}, shape=rectangle, rounded corners=2mm, inner sep=1mm, outer sep=-2mm, scale=0.8, tikzit shape=circle, draw=black, fill={rgb,255: red,255; green,153; blue,51}, tikzit draw=blue, tikzit category=zx]

\tikzstyle{DMBQC X}=[inner sep=0mm, minimum size=2mm, shape=circle, draw=black, fill={rgb,255: red,78; green,146; blue,202}, tikzit category=zx]
\tikzstyle{DMBQC Y}=[inner sep=0mm, minimum size=2mm, shape=circle, draw=black, fill={rgb,255: red,255; green,255; blue,51}, tikzit category=zx]
\tikzstyle{DMBQC Z}=[inner sep=0mm, minimum size=2mm, shape=circle, draw=black, fill={rgb,255: red,235; green,71; blue,74}, tikzit category=zx]
\tikzstyle{DMBQC XY}=[inner sep=0mm, minimum size=2mm, shape=circle, draw=black, fill={rgb,255: red,96; green,187; blue,93}, tikzit category=zx]
\tikzstyle{DMBQC XZ}=[inner sep=0mm, minimum size=2mm, shape=circle, draw=black, fill={rgb,255: red,170; green,100; blue,180}, tikzit category=zx]
\tikzstyle{DMBQC YZ}=[inner sep=0mm, minimum size=2mm, shape=circle, draw=black, fill={rgb,255: red,255; green,153; blue,51}, tikzit category=zx]

\tikzstyle{Inp X}=[fill={rgb,255: red,78; green,146; blue,202}, draw=black, shape=rectangle, inner sep=0.6mm, minimum height=1.5mm, minimum width=1.5mm, tikzit category=zx]
\tikzstyle{Inp Y}=[fill={rgb,255: red,255; green,255; blue,51}, draw=black, shape=rectangle, inner sep=0.6mm, minimum height=1.5mm, minimum width=1.5mm, tikzit category=zx]
\tikzstyle{Inp XY}=[fill={rgb,255: red,96; green,187; blue,93}, draw=black, shape=rectangle, inner sep=0.6mm, minimum height=1.5mm, minimum width=1.5mm, tikzit category=zx]
\tikzstyle{small white}=[fill=white, draw=black, shape=rectangle, inner sep=0.6mm, minimum height=1.5mm, minimum width=1.5mm, tikzit category=zx]
\tikzstyle{hadamard edge}=[-, dashed, dash pattern=on 2pt off 0.5pt, thick, draw={rgb,255: red,68; green,136; blue,255}]
\tikzstyle{box edge}=[-, dashed, dash pattern=on 2pt off 0.5pt, thick, draw={rgb,255: red,203; green,192; blue,225}]
\tikzstyle{brace edge}=[-, tikzit draw=blue, decorate, decoration={brace,amplitude=1mm,raise=-1mm}]
\tikzstyle{diredge}=[->]
\tikzstyle{double edge}=[-, double, shorten <=-1mm, shorten >=-1mm, double distance=2pt]
\tikzstyle{gray edge}=[-, {gray!70!white}, thick]
\tikzstyle{pointer edge}=[->, very thick, gray]
\tikzstyle{boldedge}=[-, line width=1.2pt, shorten <=-0.17mm, shorten >=-0.17mm]
\tikzstyle{boldedge red}=[<->, line width=1.4pt, shorten <=-0.17mm, shorten >=-0.17mm, draw=red, tikzit draw=red]
\tikzstyle{boldedge blue}=[-, line width=1.1pt, shorten <=-0.17mm, shorten >=-0.17mm, draw=cyan!90!black, tikzit draw=cyan!90!black]
\tikzstyle{dashed black}=[-, dashed, dash pattern=on 2pt off 0.5pt, thick]

\usepackage{braket}
\usepackage{amsmath}
\usepackage{subcaption}
\usepackage{biblatex}
\usepackage{booktabs}
\usepackage{hyperref}
\usepackage{url}
\bibliography{sources}

\ifpdf
  \usepackage{underscore}         %
  \usepackage[T1]{fontenc}        %
\else
  \usepackage{breakurl}           %
\fi

\title{MBQuIDE:\\ An interactive editor for measurement-based quantum computing}

\author{\IEEEauthorblockN{Adrian Mülthaler\IEEEauthorrefmark{1}, Korbinian Staudacher\IEEEauthorrefmark{2}}
	\IEEEauthorblockA{\textit{MNM-Team} \\
		\textit{Ludwig-Maximilians-Universität München}
		Munich, Germany \\
		Email: \IEEEauthorrefmark{1} adrian@cis.lmu.de, \IEEEauthorrefmark{2} staudacher@nm.ifi.lmu.de}
}

\begin{document}
\maketitle

\begin{abstract}
	We introduce MBQuIDE, a web-based interactive editor for the design and analysis of measurement-based quantum computation (MBQC). The editor provides an intuitive interface for visualizing measurement patterns using a compact graph representation, while simultaneously displaying flow properties essential for deterministic computation. MBQuIDE supports both conversions from quantum circuits to measurement patterns as well as constructing measurement patterns from scratch via an interactive drag-and-drop interface. Leveraging a high-performance C++ backend, MBQuIDE facilitates the application of flow-preserving rewrite rules and offers a responsive visual simulation of measurement-based quantum computations. By combining powerful computational capabilities with an accessible user experience, MBQuIDE may serve as a valuable resource for researchers seeking to design and optimize MBQC patterns, as well as for students learning the principles of measurement-based quantum computing.
\end{abstract}


\section{Introduction}
The circuit and the measurement-based model of quantum computing are two fundamentally different concepts of quantum computation: While the circuit model represents computation as a reversible sequence of unitary gates on a set of qubits~\cite{nielsen2010quantum}, computation in the measurement-based model is mainly driven via single-qubit measurements on an entangled resource state~\cite{danos2007measurement}. Although the circuit model is the de facto standard for abstracting quantum hardware instructions~\cite{ladd2010quantum}, designing quantum algorithms~\cite{nielsen2010quantum}, or teaching quantum computing~\cite{scott2018,de2019quantum}, the measurement-based model sometimes better captures physical settings such as in photonic quantum computing~\cite{walther2005experimental} and offers a different perspective on quantum computation which is useful in several compilation and optimization strategies~\cite{broadbent2009parallelizing,kissinger2020reducing,staudacher_reducing_2023}.

For the quantum circuit model there exist various software tools to assist research and teaching: On one hand software packages like Qiskit~\cite{javadi2024quantum} offer a broad programming environment to design and simulate quantum circuits using Python as a programming language, on the other hand interactive editors like Quirk~\cite{gidney2016quirk}, IBM Quantum composer~\cite{ibmcomposer} or QuIDE~\cite{quide} offer step by step simulators to interactively explore the effect of gates on a quantum state. 

For measurement-based quantum computing, only few such software tools exist. In principle, measurement patterns can also be expressed as quantum circuits or ZX-diagrams where there exist various tools for interactive rewriting and simulation~\cite{kissinger_pyzx_2020,zxlive}. Yet, these tools are not tailored to the semantics of measurement-based quantum computation and often create additional visualization and simulation overhead. 

Recently, authors of~\cite{uldemolins2026graphix} proposed a software framework called \textit{Graphix} specifically targeted to measurement-based quantum computation. It allows to rewrite and simulate measurement patterns in an automated way using a compact graph representation of measurement patterns. While this framework is useful to compile and optimize measurement patterns towards predefined goals, it does not support interactive step-by-step rewriting or simulation. 

\begin{figure}[t]
    \centering
    \includegraphics[width=\linewidth]{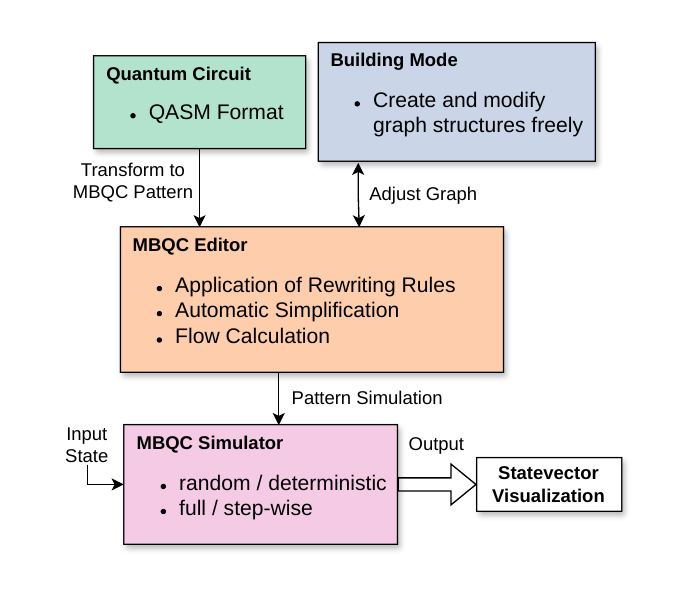}
    \caption{Overview of the MBQuIDE functionality.}
    \label{fig:pipeline}
\end{figure}

We aim to bridge this gap by providing an interactive editor called \textit{MBQuIDE}. It is available as open-source software licensed under GPLv3 at:
\begin{center}
	\url{https://github.com/mnm-team/mbquide}
\end{center}
The editor provides three core functionalities as outlined in Figure~\ref{fig:pipeline}: \begin{enumerate}
	\item Creating measurement patterns by either translating quantum circuits specified in the OpenQASM 2.0 format~\cite{cross2017open} to measurement patterns, or building them from scratch via a drag-and-drop interface.
	\item Rewriting measurement patterns with rules preserving both linear map and Pauli flow properties.
	\item Simulating measurement patterns in an interactive way following the computational order imposed by Pauli flow. The effect of measurements and corrections is shown in a state vector visualization.
\end{enumerate}
MBQuIDE follows a client-server architecture: The frontend is implemented as a React application in TypeScript, providing an interactive graphical interface, while the backend is written in C++ to ensure high computational performance and low runtime overhead. For communication the backend exposes a RESTful API built on the Crow C++ web framework, which handles HTTP request routing and response serialization.

Through this API the backend offers a range of computational expensive capabilities such as translating quantum circuits to measurement patterns, applying rewriting rules and graph operations to patterns, computing Pauli flow, and stepping through the simulation of a pattern. Importantly, the backend API is not tied to the frontend and can be queried independently, making MBQuIDE easily extensible and suitable as a foundation for downstream applications and tooling.

In the remainder of this paper we review measurement-based quantum computing in Section~\ref{sec:mbqc} and introduce a novel visualization scheme to compactly represent measurement patterns in Section~\ref{sec:graphical-representation}. The main components of the editor are presented in Sections~\ref{sec:creating-mbqc} to~\ref{sec:simulator}, including translations from the circuit model, pattern rewrites, and running patterns via a step-by-step state vector simulator. We benchmark the editor in terms of correctness and performance in Section~\ref{sec:eval} and give an outlook of the potential applications of this editor and further functionality in Section~\ref{sec:conclusion}.

\section{Measurement-based quantum computation}\label{sec:mbqc}
In measurement-based quantum computing (MBQC), or one-way quantum computing, computations are realized as a sequence of measurements on an entangled resource state, usually in the form of a \textit{graph state}~\cite{raussendorf2001,jozsa2005introductionmeasurementbasedquantum}. 

In this section, we review the formal definition of graph states and measurement patterns, then focus on deterministic computation with~\textit{flow} conditions.
\subsection{Graph states}
Graph states~\cite{hein_multi-party_2004} are stabilizer states that consist of qubits initialized in state $\ket{+}$ and entangled with $CZ$ operations. It is common to represent graph states as undirected simple graphs $G=(V,E)$ with each vertex $v\in V$ corresponding to a qubit and each edge $(v,w)\in E$ corresponding to a $CZ$ entangling operation between qubits $v$ and $w$: 
\begin{equation}
\ket{G}=\prod_{(v,w)\in E}\text{CZ}_{v,w}\ket{+}^{\otimes V}
\end{equation}
An equivalent formulation of a graph state is given by defining a Clifford group generator $S_v$ for each vertex $v\in V$:
\begin{equation}\label{eq:graph-state-stabilizer}
	S_v = X_v \prod_{w\in N(v)}Z_w.
\end{equation} 
Each qubit $v$ yields a generator with Pauli $X$ on the qubit and Pauli $Z$ on all neighbors $N(v)$. The graph state $\ket{G}$ is then defined as the state stabilized by all elements of $\{S_v\}_{v\in V}$.

\subsection{Planar measurements}
In the MBQC model, computation is carried out via irreversible single-qubit measurements projecting into the three planes of the Bloch sphere with angle $\alpha\in [0,2\pi)$~\cite{backens2021there}:
\begin{align*}
	\ket{+_{XY,\alpha}} &= \frac{1}{\sqrt{2}}\left(\ket{0} + e^{i\alpha} \ket{1} \right) \\
	\ket{-_{XY,\alpha}} &= \frac{1}{\sqrt{2}}\left(\ket{0} - e^{i\alpha} \ket{1} \right) \\
	\ket{+_{XZ,\alpha}} &= \cos\left(\frac{\alpha}{2}\right)\ket{0} + \sin\left(\frac{\alpha}{2}\right) \ket{1} \\
	\ket{-_{XZ,\alpha}} &= \sin\left(\frac{\alpha}{2}\right)\ket{0} - \cos\left(\frac{\alpha}{2}\right) \ket{1} \\
	\ket{+_{YZ,\alpha}} &= \cos\left(\frac{\alpha}{2}\right)\ket{0} + i \sin\left(\frac{\alpha}{2}\right) \ket{1} \\
	\ket{-_{YZ,\alpha}} &= \sin\left(\frac{\alpha}{2}\right)\ket{0} - i \cos\left(\frac{\alpha}{2}\right) \ket{1}
\end{align*}
Measurements projecting directly on the axes of the Bloch sphere can be simplified as follows\footnote{Note that depending on whether we measure in $0$ or $\pi$, we obtain a sign flip or, in the $Z$ measurement case, either $\ket{0}$ or $\ket{1}$}~\cite{simmons_relating_2021}: 
\begin{align*}
	\ket{+_{X,(0,\pi)}} &= \frac{1}{\sqrt{2}}\left(\ket{0} \pm \ket{1} \right) &
	\ket{-_{X,(0,\pi)}} &= \frac{1}{\sqrt{2}}\left(\ket{0} \mp \ket{1} \right) \\
	\ket{+_{Y,(0,\pi)}} &= \frac{1}{\sqrt{2}}\left(\ket{0} \pm i\ket{1} \right) &
	\ket{-_{Y,(0,\pi)}} &= \frac{1}{\sqrt{2}}\left(\ket{0} \mp i\ket{1} \right) \\
	\ket{+_{Z,(0,\pi)}} &= \ket{0},\ket{1} &
	\ket{-_{Z,(0,\pi)}} &= \ket{1},\ket{0}
\end{align*}
Since measurements are non-deterministic, the computation may take different branches. We usually take  positive measurements like $\ket{+_{XY,\alpha}}$ as the desired outcome $0$ and negative measurements like $\ket{-_{XY,\alpha}}$ as undesired outcome $1$. For the latter case we employ adaptive correction mechanisms on unmeasured qubits such that the overall computation remains unchanged. 
\subsection{Measurement patterns}
Formally measurement patterns consist of a set of qubits $V$ with subsets $I,O\subseteq V$ of input and output qubits, an assignment function $\alpha:V\setminus O\rightarrow [0,2\pi)$ assigning a measurement angle to each non-output and and a labeling function $\lambda: V\setminus O\rightarrow \{XY,XZ,YZ,X,Y,Z\}$ assigning a measurement label to each non-output. A measurement pattern is a sequence of the following commands~\cite{danos2007measurement}: \begin{itemize}
	\item Preparations $N_u$ initializing qubit $u$ in state $\ket{+}$,
	\item entangling operations $E_{u,v}$ applying a $CZ$ operation between qubits $u$ and $v$,
	\item measurements $M_u^{\lambda,\alpha}$, projecting a non-output qubit $u$ onto either $\ket{+_{\lambda,\alpha}}$ or $\ket{-_{\lambda,\alpha}}$
	\item and corrections $[X_u]^v$ or $[Z_u]^v$, which apply an $X$ or $Z$ gate conditionally onto qubit $u$ if the measurement outcome of qubit $v$ was $1$.
\end{itemize}
The intended branch of the computation where all measurement outcomes are $0$, can be written as a tuple $(\Gamma,\alpha)$. $\Gamma=(G,I,O,\lambda)$ is called a labeled open graph where the undirected graph $G=(V,E)$ represents a graph state $\ket{G}$.
The linear map implemented by a pattern is then given as 
\begin{equation}
	M_{\Gamma,\alpha} := \left(\prod_{u\in V\setminus O}\bra{+_{\lambda(u),\alpha(u)}}_u\right)E_GN_{V\setminus I}.
\end{equation}
\subsection{Flow}\label{sec:flow}
Flow conditions specify a measurement order and correction operations for undesired measurement outcomes to ensure an overall deterministic computation~\cite{danos2006determinism}. These conditions are specified as a tuple $(f,\prec)$ with correction function $f: V\setminus O \rightarrow \mathcal{P}(V\setminus I)$ and a partial order of measurements $\prec$.
Qubits are measured in the order imposed by $\prec$, and whenever an undesired measurement outcome occurs, corrections on unmeasured qubits are applied according to $f$.

There exist several types of flows. The weakest condition a labeled open graph $\Gamma$ must satisfy in order to be deterministic is known as \textit{Pauli flow}~\cite{browne2007generalized}. Pauli flow ensures \textit{strong uniform stepwise determinism}, meaning the computation is deterministic as long as corrections are applied after each measurement step for both the three planar and Pauli measurements~\cite{mhalla2011graph,mitosek_algebraic_2026}. More precisely, if an undesired outcome is obtained when measuring qubit $u$, a Pauli $X$ must be applied to every vertex in $f(u)$ and a Pauli $Z$ to all vertices in the odd neighborhood\footnote{The odd neighborhood of $M$ is the set of vertices $v \in V$ which are adjacent to an odd number of elements of $M$.} of $f(u)$. 

The partial order introduces a layering of measurements where, for each layer, all measurements can be applied simultaneously without corrections affecting other vertices in the same layer~\cite{broadbent2009parallelizing}. A Pauli flow is maximally delayed if all measurements happen as late as possible in the computation, i.e., all measurements are shifted towards layers close to the final output layer~\cite{simmons_relating_2021}. 
\begin{figure}
	\centering
	\begin{tikzpicture}
	\begin{pgfonlayer}{nodelayer}
		\node [style=vertex set] (0) at (-0.5, 0.75) {};
		\node [style=vertex set] (1) at (-0.5, -0.5) {};
		\node [style=vertex] (2) at (-2, 0.75) {};
		\node [style=vertex] (3) at (-2, -0.5) {};
		\node [style=small white] (13) at (-3.5, 0.75) {};
		\node [style=small white] (14) at (-3.5, -0.5) {};
		\node [style=vertex] (15) at (-3.5, 0.75) {};
		\node [style=vertex] (16) at (-3.5, -0.5) {};
		\node [style=none] (19) at (2, 2.75) {};
		\node [style=none] (20) at (2, -1.75) {};
		\node [style=none] (21) at (4, 2.75) {};
		\node [style=none] (22) at (4, -1.75) {};
		\node [style=none] (23) at (0.5, 1.5) {};
		\node [style=none] (25) at (13.75, 1.5) {};
		\node [style=none] (26) at (1.25, 2) {$v$};
		\node [style=none] (27) at (3, 2) {$\lambda(v)$};
		\node [style=none] (28) at (-3.85, 1.25) {$i_1$};
		\node [style=none] (29) at (-3.85, 0) {$i_2$};
		\node [style=none] (30) at (-2.35, 1.25) {$a$};
		\node [style=none] (31) at (-2.35, 0) {$b$};
		\node [style=none] (32) at (-0.75, 1.25) {$o_1$};
		\node [style=none] (33) at (-0.75, 0) {$o_2$};
		\node [style=none] (34) at (1.25, 1) {$i_1$};
		\node [style=none] (38) at (6, 2.75) {};
		\node [style=none] (39) at (6, -1.75) {};
		\node [style=none] (40) at (9.75, 2.75) {};
		\node [style=none] (41) at (9.75, -1.75) {};
		\node [style=none] (42) at (1.25, 0.25) {$i_2$};
		\node [style=none] (43) at (1.25, -0.5) {$a$};
		\node [style=none] (44) at (1.25, -1.25) {$b$};
		\node [style=none] (45) at (3, 1) {$X$};
		\node [style=none] (46) at (3, 0.25) {$XY$};
		\node [style=none] (47) at (3, -0.5) {$X$};
		\node [style=none] (48) at (3, -1.25) {$XY$};
		\node [style=none] (49) at (5, 1) {$a,o_2$};
		\node [style=none] (50) at (5, 0.25) {$b$};
		\node [style=none] (51) at (5, -0.5) {$o_1$};
		\node [style=none] (52) at (5, -1.25) {$o_2$};
		\node [style=none] (53) at (7.75, 1) {$i_1,o_1$};
		\node [style=none] (54) at (7.75, 0.25) {$i_2,a,o_2$};
		\node [style=none] (55) at (7.75, -0.5) {$a$};
		\node [style=none] (56) at (7.75, -1.25) {$b$};
		\node [style=none] (57) at (12, 1) {$o_1,o_2$};
		\node [style=none] (58) at (12, 0.25) {$b,o_1,o_2$};
		\node [style=none] (61) at (5, 2) {$f(v)$};
		\node [style=none] (62) at (8, 2) {$Odd(f(v))$};
		\node [style=none] (63) at (12, 2) {$\{u|v\prec u\}$};
		\node [style=none] (64) at (12, -0.5) {$o_1,o_2$};
		\node [style=none] (65) at (12, -1.25) {$o_1,o_2$};
	\end{pgfonlayer}
	\begin{pgfonlayer}{edgelayer}
		\draw (15) to (2);
		\draw (3) to (16);
		\draw (3) to (2);
		\draw (2) to (0);
		\draw (1) to (3);
		\draw (25.center) to (23.center);
		\draw (20.center) to (19.center);
		\draw (22.center) to (21.center);
		\draw (39.center) to (38.center);
		\draw (41.center) to (40.center);
	\end{pgfonlayer}
\end{tikzpicture}
	\caption{Exemplary measurement pattern with labeled open graph and maximally delayed Pauli flow.}
	\label{fig:pauli-flow-example}
\end{figure}

An example of a measurement pattern with Pauli flow is given in Figure~\ref{fig:pauli-flow-example}. The partial order shown in column $\{u|v\prec u\}$ introduces a layering with first layer $i_2$, second layer $\{i_1,a,b\}$ and final layer $\{o_1,o_2\}$.

\section{Graphical representation of measurement patterns}\label{sec:graphical-representation}
In MBQuIDE, we visualize measurement patterns by drawing their labeled open graph as an undirected graph. Existing literature distinguishes inputs and outputs from other vertices by using a rectangular box for inputs, filled circles for normal vertices and unfilled circles for outputs~\cite{danos2006determinism}. Both the labeling function $\lambda$ and the assignment of measurement angles $\alpha$ were first not included in this notation. Later work of Pius~\cite{pius2010} integrated the assignment function $\alpha$ by labeling vertices with their measurement angle. 

In our work, we also integrate the labeling function $\lambda$ into the notation by coloring vertices differently depending on their measurement label:
\begin{equation}\label{eq:label-def}
	\begin{tikzpicture}
	\begin{pgfonlayer}{nodelayer}
		\node [style=PhMBQC XY] (0) at (-6, 3.75) {$\alpha$};
		\node [style=none] (1) at (-4.5, 3.75) {$:=$};
		\node [style=none] (2) at (3.25, 3.75) {$\frac{1}{\sqrt{2}}(\bra{0}+e^{i\alpha}\bra{1})$};
		\node [style=PhMBQC XZ] (3) at (-6, 2.25) {$\alpha$};
		\node [style=none] (4) at (-4.5, 2.25) {$:=$};
		\node [style=none] (5) at (4, 2.25) {$\text{cos}(\frac{\alpha}{2})\bra{0}+\text{sin}(\frac{\alpha}{2})\bra{1}$};
		\node [style=PhMBQC YZ] (6) at (-6, 0.75) {$\alpha$};
		\node [style=none] (7) at (-4.5, 0.75) {$:=$};
		\node [style=none] (8) at (4.25, 0.75) {$\text{cos}(\frac{\alpha}{2})\bra{0}-i\,\text{sin}(\frac{\alpha}{2})\bra{1}$};
		\node [style=PhMBQC X] (9) at (-6, -0.75) {$0,\pi$};
		\node [style=PhMBQC Y] (20) at (-6, -2.25) {$0,\pi$};
		\node [style=PhMBQC Z] (25) at (-6, -3.75) {$0,\pi$};
		\node [style=none] (32) at (-2.25, 3.75) {$\bra{+_{XY,\alpha}}$};
		\node [style=none] (33) at (-2.25, 2.25) {$\bra{+_{XZ,\alpha}}$};
		\node [style=none] (34) at (-2.25, 0.75) {$\bra{+_{YZ,\alpha}}$};
		\node [style=none] (35) at (0, 3.75) {$=$};
		\node [style=none] (36) at (0, 2.25) {$=$};
		\node [style=none] (37) at (0, 0.75) {$=$};
		\node [style=none] (38) at (-4.5, -0.75) {$:=$};
		\node [style=none] (39) at (-4.5, -2.25) {$:=$};
		\node [style=none] (40) at (-4.5, -3.75) {$:=$};
		\node [style=none] (41) at (-2.25, -0.75) {$\bra{+_{X,\left(0,\pi\right)}}$};
		\node [style=none] (42) at (-2.25, -2.25) {$\bra{+_{Y,(0,\pi)}}$};
		\node [style=none] (43) at (-2.25, -3.75) {$\bra{+_{Z,(0,\pi)}}$};
		\node [style=none] (44) at (0, -0.75) {$=$};
		\node [style=none] (45) at (0, -2.25) {$=$};
		\node [style=none] (46) at (0, -3.75) {$=$};
		\node [style=none] (47) at (2.75, -0.75) {$\frac{1}{\sqrt{2}}(\bra{0}\pm\bra{1})$};
		\node [style=none] (48) at (3, -2.25) {$\frac{1}{\sqrt{2}}(\bra{0}\mp i\bra{1})$};
		\node [style=none] (49) at (2, -3.75) {$\bra{0},\bra{1}$};
	\end{pgfonlayer}
\end{tikzpicture}
\end{equation}
Vertices with axial $X,\,Y$ and $Z$ measurements obtain the three primary colors blue, yellow, and red, whereas vertices with planar measurements obtain the corresponding color combination from the primary colors, e.g.: $XY$ consists of both $X$(blue) and $Y$(yellow), therefore its color is green.
Unlabeled vertices correspond to qubits with measurement angle $0$ and unmeasured qubits, like outputs or qubits where the measurement angle is not important, are displayed as a circled empty white vertices $\begin{tikzpicture}
	\begin{pgfonlayer}{nodelayer}
		\node [style=white dot] (0) at (0, 0) {};
	\end{pgfonlayer}
\end{tikzpicture}
$.

Correcting undesired measurement results or applying rewriting rules may impose additional Clifford operators on the output qubits~\cite{simmons_relating_2021}. These operators, to which we refer as \textit{output adjustments}, form a sequence of corrective gates that need to be applied on output qubits after the pattern has been executed. 
Since all output adjustments belong to the single-qubit Clifford group, we make use of the stabilizer formalism to efficiently store and represent the operators rather than maintaining an explicit list of gates~\cite{aaronson2004improved}. For each output we add a stabilizer tableau encoding the corresponding single-qubit circuit with its $X$ and $Z$ stabilizers as shown in Table~\ref{tab:out-adj}. This representation remains compact regardless of how many adjustments have been accumulated. 
\begin{table}
	\centering
	
	\begin{subtable}{0.22\textwidth}
		\centering
		\begin{tabular}{|c|c|c|}
			\hline\vspace{.2em}
			\textbf{In} & \textbf{Out} & \textbf{S} \\
			\hline
			X & X & + \\
			Z & Z & + \\
			\hline
		\end{tabular}
		\caption{Tableau encoding the identity gate.}
	\end{subtable}
	\begin{subtable}{0.22\textwidth}
		\centering
		\begin{tabular}{|c|c|c|}
			\hline\vspace{.2em}
			\textbf{In} & \textbf{Out} & \textbf{S} \\
			\hline
			X & Z & - \\
			Z & Y & - \\
			\hline
		\end{tabular}
		\caption{Tableau encoding the gate sequence $R_{z}(-\frac{\pi}{2})\cdot R_{x}(\frac{\pi}{2})$.}
	\end{subtable}
	
	\caption{Two examples of stabilizer tableaux to represent output adjustments following Ref.~\cite{gidney_stim_2021}. Each row describes how a Pauli operator at \texttt{In} is mapped to a Pauli operator at \texttt{Out} through the accumulated sequence of Clifford gates. The column \texttt{S} tracks changes in the operator sign.} %
	\label{tab:out-adj}
\end{table}

\section{Creating measurement patterns}\label{sec:creating-mbqc}
This section focuses on how measurement patterns are created inside the editor. At program start, users can choose whether to load a measurement pattern from a quantum circuit specified in the OpenQASM 2.0 format~\cite{cross2017open}, or build measurement patterns manually from scratch.

\subsection{Reading in QASM circuits}
\begin{figure}
	\centering
	\includegraphics[width=\linewidth]{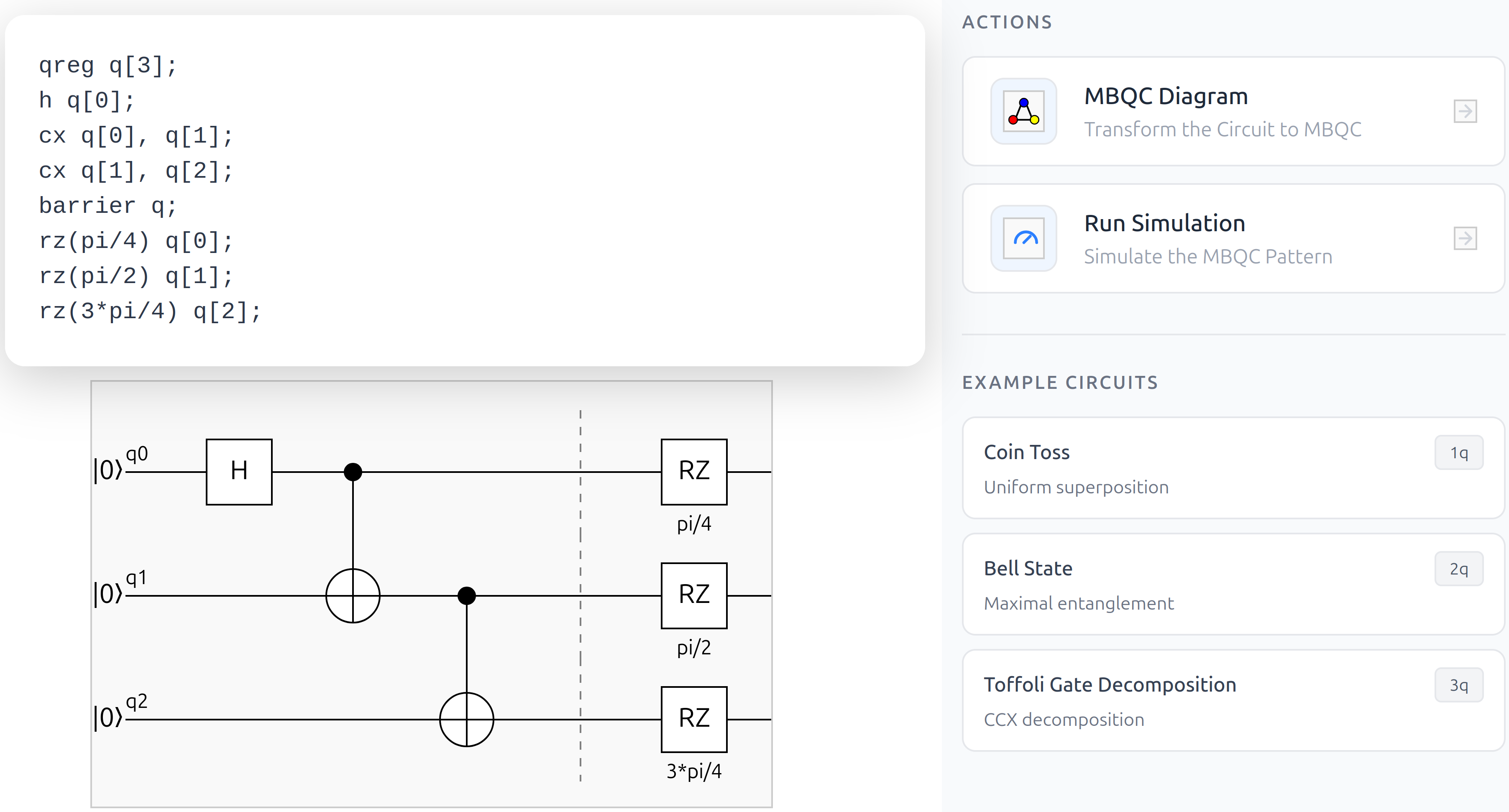}
	\caption{Editor window to read in quantum circuits specified in OpenQASM 2.0 format.}
	\label{fig:read-in-circuits}
\end{figure}

When reading in measurement patterns from OpenQASM circuits, users can specify circuits either manually by typing in commands from the OpenQASM language into a code field or loading QASM files directly into the editor. For easy verification and visual feedback on the QASM code, a real-time quantum circuit visualization of the current code is shown below the editor (cf. Figure~\ref{fig:read-in-circuits}).

To translate quantum circuits to measurement patterns, we first transpile a circuit towards the universal gate set $\{J(\alpha),CZ\}$ where $J(\alpha)$ is a single qubit gate equivalent to $H R_z(\alpha)$. This is done by replacing gates with their $J,CZ$ counterpart as for instance outlined in~\cite{zilk2022compiler}. In a second step, we employ the method outlined in~\cite{broadbent2009parallelizing} to translate the circuits to measurement patterns with the following rewrites:
\[
   \begin{tikzpicture}
	\begin{pgfonlayer}{nodelayer}
		\node [style=Inp XY] (9) at (-0.75, -0.5) {$\alpha$};
		\node [style=white phase] (10) at (0.75, -0.5) {};
		\node [style=none] (11) at (-5, 0.75) {};
		\node [style=none] (12) at (4.75, 0.75) {};
		\node [style=none] (13) at (-2, 2) {};
		\node [style=none] (14) at (-2, -2) {};
		\node [style=none] (15) at (-3.75, 1.5) {Gate};
		\node [style=none] (16) at (-3.75, -0.5) {Pattern};
		\node [style=none] (21) at (0, 1.5) {$J(-\alpha)$};
		\node [style=none] (27) at (3.25, 1.5) {CZ};
		\node [style=none] (45) at (1.75, 2) {};
		\node [style=none] (46) at (1.75, -2) {};
		\node [style=white phase] (57) at (3.25, 0) {};
		\node [style=Inp X] (58) at (3.25, 0) {};
		\node [style=white phase] (59) at (3.25, -1.25) {};
		\node [style=Inp X] (60) at (3.25, -1.25) {};
	\end{pgfonlayer}
	\begin{pgfonlayer}{edgelayer}
		\draw (10) to (9);
		\draw (11.center) to (12.center);
		\draw [style=double edge] (13.center) to (14.center);
		\draw (45.center) to (46.center);
		\draw (58) to (60);
	\end{pgfonlayer}
\end{tikzpicture}
\]
We step through the quantum circuit from left to right and append the corresponding pattern to the current outputs of the measurement pattern for each gate in the circuit.
Figure~\ref{fig:circuit-to-mbqc} shows this translation for an exemplary quantum circuit.

Due to visualization reasons, we currently require inputs and outputs of a pattern to be distinct from each other. In case that the QASM translation results in a pattern where one input is also an output, we add identities of the following form: 
\[
   \begin{tikzpicture}
	\begin{pgfonlayer}{nodelayer}
		\node [style=white phase] (0) at (-1, 0) {};
		\node [style=Inp X] (1) at (-1, 0) {};
		\node [style=none] (2) at (0, 0) {$=$};
		\node [style=Inp X] (3) at (1, 0) {};
		\node [style=DMBQC X] (4) at (2.5, 0) {};
		\node [style=white phase] (6) at (4, 0) {};
	\end{pgfonlayer}
	\begin{pgfonlayer}{edgelayer}
		\draw (3) to (4);
		\draw (6) to (4);
	\end{pgfonlayer}
\end{tikzpicture}
\]

\subsection{Building measurement patterns}
For constructing or freely modifying a graph, the editor provides a dedicated building mode, where semantic preservation is intentionally disabled to allow full structural control. In this mode, new vertices are created by dragging them from a set of example vertices onto the graph area, each representing a different vertex type. Input vertices are created by hovering an empty input vertex over one of the $X$, $Y$, or $XY$ example vertices to select the desired basis. The phase $\alpha$ can be assigned to any vertex $u\in V\setminus O$ by specifying it as a multiple of $\pi$. Vertices can also be deleted and edges can be added or removed freely between any vertices. Upon leaving the building mode, all of these structural operations are disabled, and only the semantics-preserving rewriting rules remain available.

\subsection{Flow computation}
MBQuIDE supports Pauli flow computation and visualization directly on the current pattern. The flow is calculated in the backend as a maximally delayed focused Pauli flow using the algorithm of~\cite{mitosek_algebraic_2026}. If a valid flow exists, the vertices are automatically arranged into vertical layers that reflect the partial order in which qubits must be measured. 

The correction sets are conveyed through a color-coded glow effect: Clicking on a vertex $u$ highlights it in blue, while all vertices in $f(u)$ are shown in orange, and the odd neighbors of $f(u)$ are highlighted in green (cf. Figure \ref{fig:screenshot}). Rewriting rules can still be applied at this stage and, except for relabeling from axial to planar bases, all implemented rewriting rules are Pauli flow-preserving. Since any modification to the graph changes flow properties, the user may then need to recompute the flow. Once the user is satisfied with the pattern, it can be forwarded to the simulator.

\section{Rewriting measurement patterns}

In the rewriting mode, users can rewrite measurement patterns without changing the underlying computation they represent. This is useful to restructure and optimize patterns towards lower qubit count or entangling operations. By selecting one or multiple vertices, users can choose which rewrite rule to apply. It is automatically checked beforehand which rule can be applied on the selected vertices such that only allowed rules can be applied serving as a scaffold to inexperienced users. If a rule is not allowed on the selected vertices the corresponding button is grayed out and not clickable. We also provide functionality to undo and redo rewriting steps for easier control. 

Our editor currently supports a subset of the complete flow preserving rewrite rule set for measurement patterns specified in~\cite{backens2026completenessflowpreservingrewriterules}. This subset is commonly used for measurement pattern rewrite schemes~\cite{backens2021there,simmons_relating_2021,staudacher_diss} and rule applications preserve Pauli flow without having to compute the specific Pauli flow beforehand. While these rules are commonly expressed in ZX-calculus, we here provide an equivalent definition using our graphical representation:

\subsection{Relabeling} For a vertex $u \in V\setminus O$, the measurement basis can be switched between an axial and a planar basis, provided the corresponding measurement angle satisfies $\alpha(u) \in \{0,\frac{\pi}{2}, - \frac{\pi}{2}, \pi\}$: 
\begin{equation}
	\begin{tikzpicture}
	\begin{pgfonlayer}{nodelayer}
		\node [style=PhMBQC X] (9) at (-2.75, 1.5) {$0,\pi$};
		\node [style=PhMBQC XY] (16) at (0, 1.5) {$0,\pi$};
		\node [style=none] (17) at (1.5, 1.5) {$=$};
		\node [style=PhMBQC XZ] (18) at (3, 1.5) {$\frac{\pi}{2},-\frac{\pi}{2}$};
		\node [style=none] (19) at (-1.5, 1.5) {$=$};
		\node [style=PhMBQC Y] (20) at (-2.75, 0) {$0,\pi$};
		\node [style=PhMBQC YZ] (21) at (3, 0) {$-\frac{\pi}{2},\frac{\pi}{2}$};
		\node [style=none] (22) at (1.5, 0) {$=$};
		\node [style=PhMBQC XY] (23) at (0, 0) {$\frac{\pi}{2},-\frac{\pi}{2}$};
		\node [style=none] (24) at (-1.5, 0) {$=$};
		\node [style=PhMBQC Z] (25) at (-2.75, -1.5) {$0,\pi$};
		\node [style=PhMBQC XZ] (26) at (0, -1.5) {$0,\pi$};
		\node [style=none] (27) at (1.5, -1.5) {$=$};
		\node [style=PhMBQC YZ] (28) at (3, -1.5) {$0,\pi$};
		\node [style=none] (29) at (-1.5, -1.5) {$=$};
	\end{pgfonlayer}
\end{tikzpicture}
\end{equation}
While relabeling planar measurements to Pauli measurements always preserves Pauli flow of a pattern~\cite{simmons_relating_2021}, the converse is not true, i.e., Pauli measurements cannot be relabeled back to planar measurements in the general case~\cite{backens2025inserting}.

\subsection{Z-Measurement Deletion}\label{subsubsec:z-deletion} We can remove any vertex $u$ with $\alpha(u)\in \{0,\pi\}$ and $\lambda(u) \in \{XZ,YZ,Z\}$ from the pattern without changing the computation. 
In case that $\alpha(u)=\pi$ all neighbors $v \in N(u)$ have their measurement angles updates as
\begin{equation}
	\alpha'(v)=
	\begin{cases}
		\alpha(v)+\pi, & \text{if } \lambda(v)\in\{XY,X,Y\},\\
		-\alpha(v), & \text{if } \lambda(v)\in\{XZ,YZ\}.
	\end{cases}
\end{equation}
Additionally, in this case any output vertices adjacent to $u$ receive a corrective $Z$ gate.

\begin{figure}
	\centering
	\begin{tikzpicture}
	\begin{pgfonlayer}{nodelayer}
		\node [style=PhMBQC X] (0) at (-3.6, 2) {$0,\pi$};
		\node [style=PhMBQC Y] (1) at (-3.6, 1) {$0,\pi$};
		\node [style=PhMBQC Z] (2) at (-3.6, 0) {$0,\pi$};
		\node [style=PhMBQC XY] (3) at (-3.6, -1) {$\alpha$};
		\node [style=PhMBQC XZ] (4) at (-3.6, -2) {$\alpha$};
		\node [style=PhMBQC YZ] (5) at (-3.6, -3) {$\alpha$};
		\node [style=PhMBQC X] (6) at (-1.25, 2) {$0,\pi$};
		\node [style=PhMBQC Z] (7) at (-1.25, 1) {$0,\pi$};
		\node [style=PhMBQC Y] (8) at (-1.25, 0) {$\pi,0$};
		\node [style=PhMBQC X] (9) at (1.5, 2) {$0,\pi$};
		\node [style=PhMBQC Y] (10) at (1.5, 1) {$0,\pi$};
		\node [style=PhMBQC Z] (11) at (1.5, 0) {$0,\pi$};
		\node [style=PhMBQC XY] (12) at (1.5, -1) {$\beta$};
		\node [style=PhMBQC XZ] (13) at (1.5, -2) {$\beta$};
		\node [style=PhMBQC YZ] (14) at (1.5, -3) {$\beta$};
		\node [style=PhMBQC Y] (15) at (4.1, 2) {$\pi,0$};
		\node [style=PhMBQC X] (16) at (4.1, 1) {$0,\pi$};
		\node [style=PhMBQC Z] (17) at (4.1, 0) {$0,\pi$};
		\node [style=PhMBQC XY] (18) at (4.1, -1) {$\beta-\frac{\pi}{2}$};
		\node [style=PhMBQC YZ] (19) at (4.1, -2) {$-\beta$};
		\node [style=PhMBQC XZ] (20) at (4.1, -3) {$\beta$};
		\node [style=none] (21) at (0, 5) {};
		\node [style=none] (22) at (0, -4) {};
		\node [style=PhMBQC XZ] (23) at (-1.25, -1) {$\frac{\pi}{2}-\alpha$};
		\node [style=PhMBQC XY] (24) at (-1.25, -2) {$\alpha-\frac{\pi}{2}$};
		\node [style=PhMBQC YZ] (25) at (-1.25, -3) {$\alpha+\frac{\pi}{2}$};
		\node [style=none] (26) at (-4.75, 3) {};
		\node [style=none] (27) at (5, 3) {};
		\node [style=none] (28) at (2.75, 4) {};
		\node [style=none] (29) at (2.75, -4) {};
		\node [style=none] (30) at (-2.5, 4) {};
		\node [style=none] (31) at (-2.5, -4) {};
		\node [style=none] (32) at (-3.6, 3.5) {before};
		\node [style=none] (33) at (1.5, 3.5) {before};
		\node [style=none] (34) at (-1.25, 3.5) {after};
		\node [style=none] (35) at (4.1, 3.5) {after};
		\node [style=none] (36) at (-2.5, 4.75) {$u$};
		\node [style=none] (37) at (2.75, 4.75) {$w\in N(u)$};
	\end{pgfonlayer}
	\begin{pgfonlayer}{edgelayer}
		\draw [style=double edge] (21.center) to (22.center);
		\draw (26.center) to (27.center);
		\draw (28.center) to (29.center);
		\draw (30.center) to (31.center);
	\end{pgfonlayer}
\end{tikzpicture}
	\caption{Updates on measurement pattern for local complementation on vertex $u$, that is applying Clifford operations $R_x(+\frac{\pi}{2})$ on $u$ and $R_z(-\frac{\pi}{2})$ on all neighbors $N(u)$.}
	\label{fig:lcomp}
\end{figure}

\subsection{Z-Measurement Insertion}\label{subsubsec:z-insertion} Since removing a vertex $u$ with $\lambda(u)=Z$ and $\alpha(u)=0$ leaves the computation unchanged, the reverse operation is also valid: A vertex $u$ with $\lambda(u)=Z$ and $\alpha(u)=0$ can be freely inserted into the graph and connected to any subset of other vertices without affecting the computation.

\subsection{YZ-unfusion}\label{subsubsec:yz-unfusion}
YZ-unfusion attaches a new $YZ$-measured vertex $v$ to a single $XY$-measured vertex $u\in V\setminus O$. The original measurement angles $\alpha$ of $u$ can be split between the vertices such that $u$ has angle $\beta$ and $v$ angle $\beta-\alpha$~\cite{backens2025inserting,staudacher_diss}:
\begin{equation}
	\begin{tikzpicture}
	\begin{pgfonlayer}{nodelayer}
		\node [style=PhMBQC XY] (0) at (-3, 0) {$\alpha$};
		\node [style=none] (1) at (-1.5, 0) {$=$};
		\node [style=PhMBQC XY] (2) at (0, 0) {$\beta$};
		\node [style=PhMBQC YZ] (3) at (2, 0) {$\beta-\alpha$};
		\node [style=none] (4) at (-3, -0.85) {$u$};
		\node [style=none] (5) at (0, -0.85) {$u$};
		\node [style=none] (6) at (2, -0.85) {$v$};
	\end{pgfonlayer}
	\begin{pgfonlayer}{edgelayer}
		\draw (2) to (3);
	\end{pgfonlayer}
\end{tikzpicture}
\end{equation}
This rewrite leaves the linear map of the pattern unchanged for any choice of $\beta$ and preserves Pauli flow.
Since the target angle $\beta$ can be chosen freely, we expose YZ-unfusion in the editor as a direct-manipulation drag interaction rather than a rule selected from a menu: dragging a handle on an $XY$-measured vertex splits off a $YZ$-measured pendant vertex, with $\alpha$ and $\beta$ updated continuously as the handle is dragged.

\subsection{Local Complementation} Local complementation about a vertex $u \in V \setminus O$ is defined as follows:
\begin{equation}
	G \star u := (V, E \Delta\{(v,u),(w,u)\in E \land v\neq w\}),
\end{equation}
where $G\star u$ denotes the resulting graph and $\Delta$ is the symmetric difference. Intuitively, this toggles all edges between the neighbors of $u$. The corresponding updates to the measurement labels and angles of $u$ and its neighbors are given in Figure~\ref{fig:lcomp}. Furthermore, every output adjacent to $u$ acquires an $RZ(-\frac{\pi}{2})$ gate and if $u$ itself is an output, an $RX(\frac{\pi}{2})$ gate.

\subsection{Pivot}\label{subsubsec:pivot} A pivot operation on an edge $G\land uv, (u,v)\in E$ exchanges the two vertices and complements the edges between three particular subsets: the common neighborhood, the exclusive neighborhood of $u$, and the exclusive neighborhood of $v$. This operation can always be decomposed into three local complementations in sequence:
\begin{equation}
	G\land uv = G \star u \star v \star u = G \star v \star u \star v
\end{equation}
Similarly to local complementation, the measurement labels and angles of the affected vertices are updated accordingly, and any outputs neighboring $u$ or $v$ receive the appropriate gate corrections.

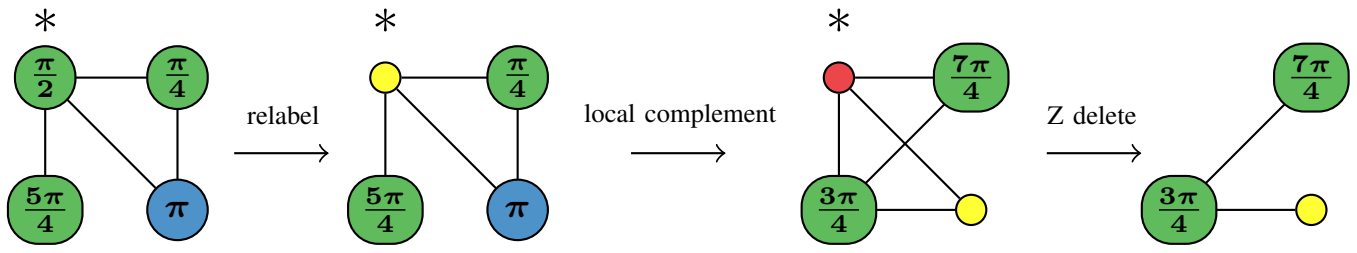
\begin{figure}
	\centering
	\begin{tikzpicture}
	\begin{pgfonlayer}{nodelayer}
		\node [style=DMBQC Y] (0) at (-5, 1) {};
		\node [style=PhMBQC XY] (1) at (-9.5, 1) {$\frac{\pi}{2}$};
		\node [style=PhMBQC XY] (2) at (-9.5, -0.75) {$\frac{5\pi}{4}$};
		\node [style=PhMBQC XY] (3) at (-7.75, 1) {$\frac{\pi}{4}$};
		\node [style=PhMBQC X] (4) at (-7.75, -0.75) {$\pi$};
		\node [style=PhMBQC XY] (5) at (-5, -0.75) {$\frac{5\pi}{4}$};
		\node [style=PhMBQC XY] (6) at (-3.25, 1) {$\frac{\pi}{4}$};
		\node [style=PhMBQC X] (7) at (-3.25, -0.75) {$\pi$};
		\node [style=DMBQC Z] (8) at (1, 1) {};
		\node [style=PhMBQC XY] (9) at (1, -0.75) {$\frac{3\pi}{4}$};
		\node [style=PhMBQC XY] (10) at (2.75, 1) {$\frac{7\pi}{4}$};
		\node [style=DMBQC Y] (11) at (2.75, -0.75) {};
		\node [style=PhMBQC XY] (12) at (5.5, -0.75) {$\frac{3\pi}{4}$};
		\node [style=PhMBQC XY] (13) at (7.25, 1) {$\frac{7\pi}{4}$};
		\node [style=DMBQC Y] (14) at (7.25, -0.75) {};
		\node [style=none] (15) at (-9.5, 1.75) {$\ast$};
		\node [style=none] (16) at (-5, 1.75) {$\ast$};
		\node [style=none] (17) at (1, 1.75) {$\ast$};
		\node [style=none] (18) at (-7, 0) {};
		\node [style=none] (19) at (-5.75, 0) {};
		\node [style=none] (20) at (-6.35, 0.5) {\tiny relabel};
		\node [style=none] (21) at (-1.75, 0) {};
		\node [style=none] (22) at (-0.5, 0) {};
		\node [style=none] (23) at (-1.1, 0.5) {\tiny local complement};
		\node [style=none] (24) at (3.75, 0) {};
		\node [style=none] (25) at (5, 0) {};
		\node [style=none] (26) at (4.35, 0.5) {\tiny Z delete};
	\end{pgfonlayer}
	\begin{pgfonlayer}{edgelayer}
		\draw (2) to (1);
		\draw [in=180, out=0] (1) to (3);
		\draw (1) to (4);
		\draw (0) to (6);
		\draw (0) to (7);
		\draw (5) to (0);
		\draw (8) to (10);
		\draw (8) to (11);
		\draw (9) to (8);
		\draw (3) to (4);
		\draw (6) to (7);
		\draw (9) to (10);
		\draw (11) to (9);
		\draw (12) to (13);
		\draw (14) to (12);
		\draw [style=diredge] (18.center) to (19.center);
		\draw [style=diredge] (21.center) to (22.center);
		\draw [style=diredge] (24.center) to (25.center);
	\end{pgfonlayer}
\end{tikzpicture}
	\caption{Exemplary rewrites on a measurement pattern: First, we relabel the marked $XY$ vertex as $Y$ measurement; then we apply local complementation on the relabeled vertex; and finally, we remove the now $Z$-measured vertex from the pattern.}
	\label{fig:rewrite-example}
\end{figure}
\begin{figure*}[t]
	\centering
	\input{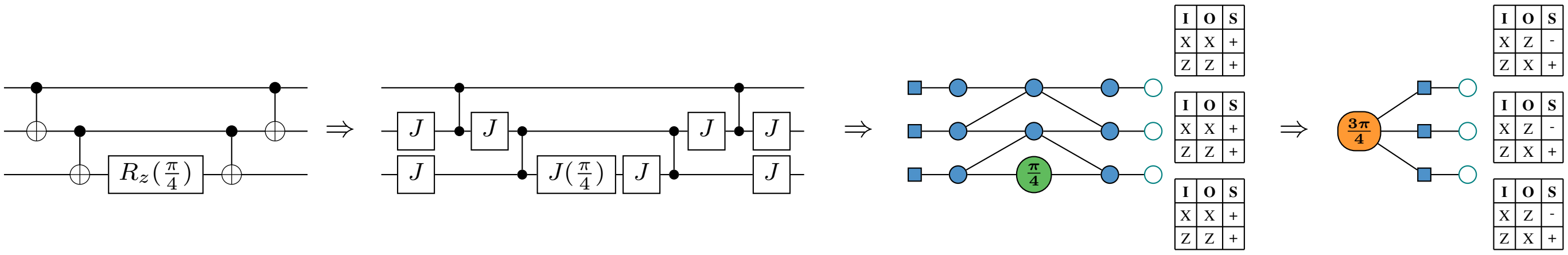}
	\caption{Conversion from quantum circuits to simplified measurement-patterns. First, the circuit is transpiled into the universal $CZ,J(\alpha)$ gate set; then, the circuit is translated into an MBQC pattern with suitable input and output extensions. In our editor, the diagram can then be simplified to the rightmost pattern using pivot rewrites on all non-input $X$ measurements.}
	\label{fig:circuit-to-mbqc}
\end{figure*}
\subsection{Automated rewriting}\label{subsec:automatic}
Besides applying manual rewrites, MBQuIDE provides two automatic routines to keep patterns compact as they grow: \emph{Reduce Nodes} and \emph{Reduce Edges}. Both serve the same overall purpose of reducing a pattern's complexity, but target different aspects of the graph: Reduce Nodes minimizes the number of vertices by eliminating non-input Clifford-angle measurements, whereas Reduce Edges instead minimizes the number of edges, aiming for a simpler entanglement structure.

\emph{Reduce Nodes} is adapted from simplification techniques for ZX-diagrams~\cite{duncan_graph-theoretic_2020}. It removes every non-input measurement with a Clifford angle from the pattern by combining relabeling of planar measurements ($r$), local complementation ($lc$) and pivoting ($p$) to turn it into a Z measurement and subsequently remove it from the pattern:
\begin{equation}
    \begin{tikzpicture}
	\begin{pgfonlayer}{nodelayer}
		\node [style=PhMBQC Y] (0) at (-0.75, 1.25) {$0,\pi$};
		\node [style=PhMBQC YZ] (1) at (-3.5, 0.5) {$-\frac{\pi}{2},\frac{\pi}{2}$};
		\node [style=PhMBQC XY] (2) at (-3.5, 2) {$\frac{\pi}{2},-\frac{\pi}{2}$};
		\node [style=none] (3) at (-2.25, 2) {};
		\node [style=none] (4) at (-1.5, 1.5) {};
		\node [style=none] (5) at (-2.25, 0.5) {};
		\node [style=none] (6) at (-1.5, 1) {};
		\node [style=none] (7) at (0.15, 1.25) {};
		\node [style=none] (8) at (1.15, 1.25) {};
		\node [style=PhMBQC Z] (9) at (2, 1.25) {$0,\pi$};
		\node [style=PhMBQC X] (20) at (0.075, -2) {$0,\pi$};
		\node [style=PhMBQC XY] (21) at (-3.35, -1.25) {$0,\pi$};
		\node [style=PhMBQC XZ] (22) at (-3.35, -2.75) {$\frac{\pi}{2},-\frac{\pi}{2}$};
		\node [style=none] (23) at (-1.525, -1.25) {};
		\node [style=none] (24) at (-0.775, -1.75) {};
		\node [style=none] (25) at (-1.525, -2.75) {};
		\node [style=none] (26) at (-0.775, -2.25) {};
		\node [style=none] (27) at (1.825, -2) {};
		\node [style=none] (28) at (2.825, -2) {};
		\node [style=white dot] (30) at (-2, -1.25) {};
		\node [style=white dot] (31) at (-2, -2.75) {};
		\node [style=white dot] (32) at (1.325, -2) {};
		\node [style=PhMBQC Z] (33) at (4.725, -2) {$0,\pi$};
		\node [style=white dot] (34) at (3.475, -2) {};
		\node [style=PhMBQC Z] (35) at (-1.25, 4.5) {$0,\pi$};
		\node [style=PhMBQC XZ] (36) at (-3.5, 5.25) {$0,\pi$};
		\node [style=PhMBQC YZ] (37) at (-3.5, 3.75) {$0,\pi$};
		\node [style=none] (38) at (-2.75, 5.25) {};
		\node [style=none] (39) at (-2, 4.75) {};
		\node [style=none] (40) at (-2.75, 3.75) {};
		\node [style=none] (41) at (-2, 4.25) {};
		\node [style=none] (42) at (0.65, 1.75) {$lc$};
		\node [style=none] (47) at (2.325, -1.5) {$p$};
		\node [style=none] (48) at (-2.25, 5.3) {$r$};
		\node [style=none] (49) at (-2.275, 3.65) {$r$};
		\node [style=none] (50) at (-1.75, 2.05) {$r$};
		\node [style=none] (51) at (-1.775, 0.4) {$r$};
		\node [style=none] (52) at (-1, -1.2) {$r$};
		\node [style=none] (53) at (-1.025, -2.85) {$r$};
	\end{pgfonlayer}
	\begin{pgfonlayer}{edgelayer}
		\draw [style=diredge] (3.center) to (4.center);
		\draw [style=diredge] (5.center) to (6.center);
		\draw [style=diredge] (7.center) to (8.center);
		\draw [style=diredge] (23.center) to (24.center);
		\draw [style=diredge] (25.center) to (26.center);
		\draw [style=diredge] (27.center) to (28.center);
		\draw (30) to (21);
		\draw (22) to (31);
		\draw (32) to (20);
		\draw (34) to (33);
		\draw [style=diredge] (38.center) to (39.center);
		\draw [style=diredge] (40.center) to (41.center);
	\end{pgfonlayer}
\end{tikzpicture}
\end{equation}
Figure~\ref{fig:rewrite-example} shows an exemplary rewrite sequence of this simplification scheme.

Additionally, non-adjacent $YZ$-basis vertices that share the same neighbors can be merged by summing up their phases, as described in \cite{kissinger2020reducing}:
\begin{equation}
   	\begin{tikzpicture}
	\begin{pgfonlayer}{nodelayer}
		\node [style=PhMBQC YZ] (0) at (-3, 1.5) {$\alpha$};
		\node [style=PhMBQC YZ] (1) at (-1, 1.5) {$\beta$};
		\node [style=white dot] (2) at (-2, 0.75) {};
		\node [style=white dot] (4) at (-2, -1) {};
		\node [style=none] (5) at (-2, 0.15) {$\vdots$};
		\node [style=PhMBQC YZ] (6) at (1, 1.5) {$\alpha+\beta$};
		\node [style=white dot] (8) at (2, 0.75) {};
		\node [style=white dot] (9) at (2, -1) {};
		\node [style=none] (10) at (2, 0.15) {$\vdots$};
		\node [style=none] (11) at (0, 0) {$=$};
	\end{pgfonlayer}
	\begin{pgfonlayer}{edgelayer}
		\draw (1) to (2);
		\draw (1) to (4);
		\draw (0) to (2);
		\draw (4) to (0);
		\draw (6) to (8);
		\draw (9) to (6);
	\end{pgfonlayer}
\end{tikzpicture}
\end{equation}
Such functionality is particularly valuable for larger patterns where manual application of rewrite rules becomes infeasible, and moves MBQuIDE closer to serving as a practical optimization tool for MBQC.
A complete translation from quantum circuits to a simplified measurement pattern is shown in Figure~\ref{fig:circuit-to-mbqc}.

\emph{Reduce Edges} follows the greedy algorithm of~\cite{staudacher_diss}: Rather than targeting Clifford-angle measurements, it repeatedly applies whichever local complementation or pivot most reduces the pattern's total number of edges, until no such rewrite remains.
Local complementation normally rewires all of a vertex $u$'s current neighbors at once, but rewiring only a chosen subset $S$ can sometimes remove more edges than rewiring all of them. Reduce Edges makes this possible with Z-Measurement Insertion (Section~\ref{subsubsec:z-insertion}): a temporary $Z(0)$ helper vertex $z$ is inserted and connected to $u$ together with just $S$, and local complementation is then applied to $z$ instead of to $u$ directly. Since $z$'s only neighbors are $u$ and $S$, this toggles the edges within $S$ and removes $u$'s direct edges to $S$, while any other neighbors of $u$ stay untouched. As a simple example, consider a vertex fully connected to three of its neighbors, a clique of $6$ edges. Z-Measurement Insertion alone only adds $z$ and its $4$ new edges on top, temporarily growing the pattern to $10$ edges; only the subsequent local complementation on $z$ removes the original $6$-edge clique, leaving just $z$'s $4$ edges behind, for a net saving of $2$ edges at the cost of $1$ extra vertex:
\begin{equation}
	\begin{tikzpicture}
	\begin{pgfonlayer}{nodelayer}
		\node [style=white dot] (0) at (-4, 0) {};
		\node [style=white dot] (1) at (-4, 0.65) {};
		\node [style=white dot] (2) at (-4.55, -0.4) {};
		\node [style=white dot] (3) at (-3.5, -0.45) {};
		\node [style=none] (4) at (-4, -0.9) {\footnotesize $6$ edges};
		\node [style=none] (5) at (-3, 0) {};
		\node [style=none] (6) at (-1.3, 0) {};
		\node [style=none] (7) at (-2.15, 0.32) {\footnotesize $z$-insert};
		\node [style=white dot] (8) at (-0.3, 0) {};
		\node [style=white dot] (9) at (-0.3, 0.65) {};
		\node [style=white dot] (10) at (-0.85, -0.4) {};
		\node [style=white dot] (11) at (0.2, -0.45) {};
		\node [style=DMBQC Z] (12) at (0.85, 0) {};
		\node [style=none] (14) at (0.3, -0.9) {\footnotesize $10$ edges};
		\node [style=none] (15) at (1.65, 0) {};
		\node [style=none] (16) at (3.1, 0) {};
		\node [style=none] (17) at (2.5, 0.32) {\footnotesize lc};
		\node [style=white dot] (18) at (4.1, 0) {};
		\node [style=white dot] (19) at (4.1, 0.65) {};
		\node [style=white dot] (20) at (3.55, -0.4) {};
		\node [style=white dot] (21) at (4.6, -0.45) {};
		\node [style=DMBQC Y] (22) at (5.25, 0) {};
		\node [style=none] (24) at (4.7, -0.9) {\footnotesize $4$ edges};
	\end{pgfonlayer}
	\begin{pgfonlayer}{edgelayer}
		\draw (0) to (1);
		\draw (0) to (2);
		\draw (0) to (3);
		\draw (1) to (2);
		\draw (2) to (3);
		\draw (3) to (1);
		\draw [style=diredge] (5.center) to (6.center);
		\draw (8) to (9);
		\draw (8) to (10);
		\draw (8) to (11);
		\draw (9) to (10);
		\draw (10) to (11);
		\draw (11) to (9);
		\draw (12) to (8);
		\draw (12) to (9);
		\draw (12) to (10);
		\draw (12) to (11);
		\draw [style=diredge] (15.center) to (16.center);
		\draw (22) to (18);
		\draw (22) to (19);
		\draw (22) to (20);
		\draw (22) to (21);
	\end{pgfonlayer}
\end{tikzpicture}
\end{equation}
Since this trades one extra vertex for fewer edges, Reduce Edges is willing to apply it even when the immediate edge count does not improve, as long as the rewrite turns some vertex into a Z measurement: such vertices are then deleted outright (Z-Measurement Deletion, Section~\ref{subsubsec:z-deletion}), so the pattern still ends up smaller overall.

The same restricted-neighborhood trick applies to pivot, not just local complementation: Recall from Section~\ref{subsubsec:pivot} that a pivot on $(u,v)$ decomposes into three local complementations using the common and exclusive neighborhoods of $u$ and $v$. Each of these three local complementations can independently be restricted to a chosen subset in exactly the manner just described, so Reduce Edges searches over partial-neighborhood pivots the same way it does for plain local complementation.

\section{Simulator}\label{sec:simulator}
\begin{figure*}
    \centering
    \includegraphics[width=\linewidth]{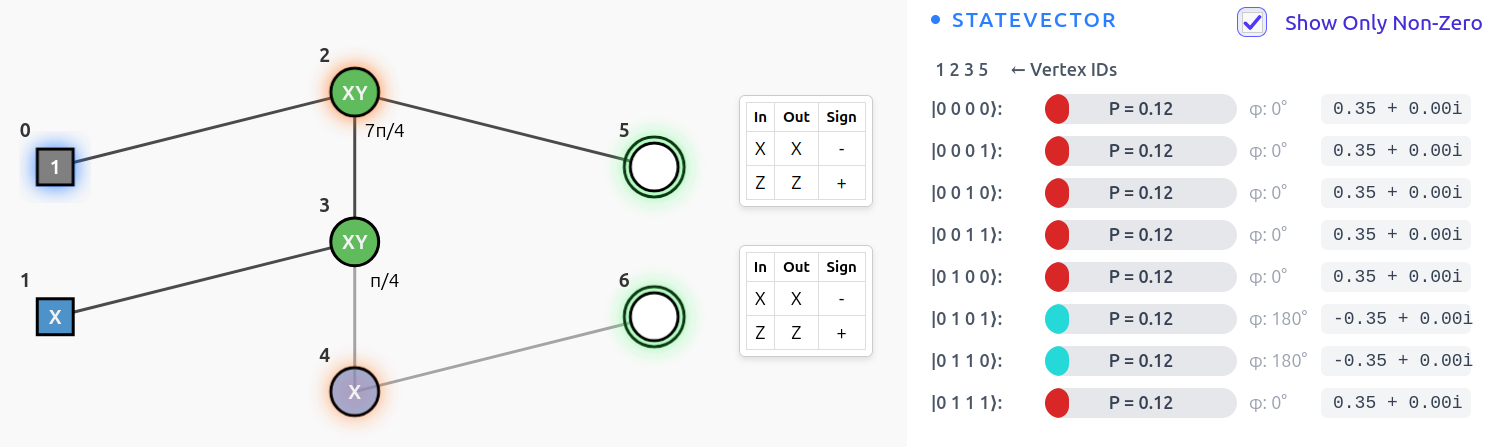}
    \caption{Screenshot of the MBQuIDE simulator. The left panel shows the current pattern state, the right panel its state vector. Vertices $4$ and $6$ are not yet initialized. Vertex 0 was measured with the undesired outcome, triggering the following corrections: Vertices $2$ and $4$ in $f(0)$ receive an X-correction (highlighted in orange), with vertex 2's angle corrected from $\frac{\pi}{4}$ to $\frac{7\pi}{4}$. The odd neighbors of $f(0)$ highlighted in green receive a $Z$-correction, which is accounted by updating the respective output adjustment tableau.}
    \label{fig:screenshot}
\end{figure*}

Given a measurement pattern with flow, the MBQuIDE simulator allows the user to step through the pattern and observe how successive measurements are applied to the underlying quantum state. MBQuIDE implements two interchangeable simulator backends for this purpose: a dense backend, which stores every amplitude of the joint quantum state explicitly in one vector, and a tensor-network backend, which instead factors the state into independent \emph{blocks}, each held as a Matrix Product State (MPS)~\cite{vidal2003efficient}, i.e.\ a chain of per-qubit tensors linked by bond indices whose dimension reflects how entangled the two sides of that cut are. A block therefore only grows as large as the entanglement it needs to represent, and separate, unentangled parts of a pattern simply live in separate blocks. 

The main components of the simulator are illustrated in Figure~\ref{fig:screenshot}: On the left we display the measurement pattern and on the right a state vector visualization of its current state.
By default, all input qubits are initialized in the $\ket{0}$ state. If the number of input qubits is small enough (below five), users may also specify a complex-valued input state vector for initialization; this works identically on both backends.
\subsection{Measurement}\label{subsec:measurement}
Users can then successively measure vertices by double-clicking on them. To measure a vertex $u$ in the corresponding orthonormal basis $\{\ket{+_{\lambda(u),\alpha(u)}},\ket{-_{\lambda(u),\alpha(u)}}\}$ we construct the unitary
\begin{equation*}
	U = \ket{+_{\lambda(u),\alpha(u)}} \bra{0} + \ket{-_{\lambda(u),\alpha(u)}} \bra{1},
\end{equation*}
and apply $U^\dagger$ to the qubit, rotating it into the computational basis. This transformation ensures that a standard $Z$-basis measurement can be performed: A qubit in state $\ket{\psi} = a\ket{+_{\lambda(u),\alpha(u)}} + b\ket{-_{\lambda(u),\alpha(u)}}$ becomes $a\ket{0} + b\ket{1}$ after applying $U^\dagger$, and measuring in the $Z$-basis recovers outcome $0$ with probability $|a|^2$ and outcome $1$ with probability $|b|^2$.

On the dense backend this is implemented efficiently by applying $U^\dagger$ directly to the state vector following the approach of \cite{jones_2019_QuEST}. We iterate once over all $2^n$ basis states and update each amplitude by mixing only the two entries that differ in the target qubit's bit position:
\begin{align*}
    \psi'_i &= U^\dagger_{00}\, \psi_i + U^\dagger_{01}\, \psi_{\bar{i}}, \quad \text{if } i_u = 0, \\
    \psi'_i &= U^\dagger_{10}\, \psi_{\bar{i}} + U^\dagger_{11}\, \psi_i, \quad \text{if } i_u = 1,
\end{align*}
where $\bar{i}$ denotes the index $i$ with the bit corresponding to qubit $u$ flipped. This requires only a single pass over the state vector at $\mathcal{O}(2^n)$ cost and no auxiliary matrix allocation. A naive implementation of measurement in an arbitrary basis would require constructing the full $2^n \times 2^n$ projection operator and performing a matrix-vector multiplication at $\mathcal{O}(4^n)$ cost. Measurement in the $Z$-basis is then performed by a second linear pass over the state vector to accumulate the probability
\begin{equation*}
    p_0 = \sum_{i:\, i_u = 0} |\psi_i|^2,
\end{equation*}
after which the outcome is sampled randomly with $P(\text{outcome} = 0) = p_0$. The state vector
is then renormalized by $1/\sqrt{p_0}$ (or $1/\sqrt{1-p_0}$), and qubit $u$ is traced out
by compacting the state vector to the $2^{n-1}$ entries.

On the tensor-network backend this probability is obtained without ever forming a dense vector: the block's MPS chain is contracted from both sides of the measured qubit's site, an ``environment contraction'' costing $\mathcal{O}(\text{block size}\cdot\chi^3)$, where $\chi$ is the block's current bond dimension. The qubit is then traced out by absorbing its collapsed bond matrix into the neighboring site tensor, which plays the same role as compacting the dense vector's indices.

While for deterministic patterns the measurement outcomes are always equi-probabilistic, guaranteeing $p_0=0.5$~\cite{mhalla2011graph}, we compute $p_0$ explicitly in all cases to retain correctness for
patterns without flow, which may be supported in future extensions of the simulator.

Optionally, the user can disable measurement randomness, in which case the simulator always selects the desired outcome rather than sampling with probability $p_0$. Since no undesired outcomes ever occur in this mode, no corrections are applied either. While this does not reflect realistic quantum behavior, it serves a useful didactic purpose, since the user can observe how the computation would proceed in the intended branch.

The measured vertex is then grayed out in the editor and gets labeled with the measurement outcome. If the outcome is $1$, we apply the graph state stabilizers given by the Pauli flow correction function, which may change future measurements and output adjustments.

Once all non-output vertices have been measured and only the output qubits remain, the accumulated output adjustments can be applied by double-clicking the respective output vertices. The stabilizer tableau is then converted into an equivalent single-qubit circuit, which is then applied to the corresponding output qubit in the simulation backend. The resulting state is the final output of the MBQC computation and is guaranteed to be the same (up to global phase), regardless of which measurement branch was taken, thanks to the corrections enforced by the flow.

Instead of manually stepping through the computation, users can also simulate the entire pattern at once.

\subsection{Dynamic memory allocation}\label{subsec:dynamic}
As proposed in~\cite{raussendorf2003measurement}, not all qubits of a pattern need to be initialized at the beginning of the computation. More precisely, to measure a vertex $u$ in the pattern, only its immediate neighbors $N(u)$ need to be initialized. Since with Pauli flow we obtain a partial order of measurements, we can determine which vertices can be measured at the current step and only activate these vertices together with their neighbors. When a vertex $u$ becomes ready to be measured according to the flow order, all of its neighbors $v \in N(u)$ that have not yet been initialized are activated. On the dense backend this means extending the state vector as $\ket{\psi'} = \ket{\psi} \otimes \ket{+}$, which costs $\mathcal{O}(2^n)$ since the whole, already exponentially large, vector has to be rebuilt. On the tensor-network backend the new qubit is instead allocated as its own separate one-qubit block, which costs only $\mathcal{O}(1)$ regardless of how many qubits are already active, since an unentangled qubit needs no representation beyond its own tensor.

Establishing the entanglement structure between newly activated qubits differs by backend as well. On the dense backend, each $CZ$ gate flips the sign of every amplitude where both qubits are $1$, an $\mathcal{O}(2^n)$ pass over the whole vector. On the tensor-network backend, a $CZ$ only touches the blocks it connects. If its two qubits are not already in the same block, their so far unentangled, product-state blocks are merged by simply concatenating their MPS chains, which needs no computation since independent blocks factor trivially. The two qubits are then brought adjacent within the chain through a network of local swaps, and the $CZ$ is applied as a two-site update via a singular value decomposition (SVD), growing only the bond between them. This SVD can optionally be truncated to a maximum bond dimension $\chi$. By default $\chi$ is unbounded, so the simulation stays exact; capping it trades some fidelity, which is tracked with a running estimate, for a hard bound on memory and runtime. This approximate simulation mode is already supported by the implementation but not exposed in the editor for reasons of simplicity. Because blocks are never forced into one joint dense vector, the cost of the tensor-network backend scales with the size of the largest entangled block rather than with the total qubit count: a graph state made up of many small, loosely connected clusters stays cheap to simulate no matter how many qubits it has in total, while the dense backend always pays for all of them at once.

Due to the dynamic allocation, the qubits represented in the simulator frequently change position. They are reordered after every activation step to keep a canonical layout, with vertex indices displayed alongside each qubit so the state visualization stays consistent (cf. Figure~\ref{fig:screenshot}). This reordering costs $\mathcal{O}(2^n)$ on the dense backend, a full permutation of the amplitude vector, but only $\mathcal{O}(n)$ on the tensor-network backend, where the blocks themselves stay untouched and only the bookkeeping of which block and chain position each qubit occupies has to be updated.

Furthermore, qubits that have already been measured are no longer needed and are traced out (Section~\ref{subsec:measurement}). This ensures that the required memory remains as small as possible throughout the simulation. The current state of each vertex is reflected visually: Qubits not yet initialized appear faded, as well as their adjacent edges, and already measured qubits are shown in gray.

While visualizing the state vector is a useful tool to analyze states with just a few qubits, the exponential growth hinders this representation from being useful for larger numbers of qubits. To keep the resource consumption low, we only display state vectors up to $7$ qubits in the editor, regardless of which backend produced them. States with a larger number of qubits are still processed in the backend but are no longer transferred to the frontend.

This dynamic allocation strategy, activating a vertex only once it is needed and tracing a qubit out the moment it is measured, therefore benefits both backends, but for different reasons. For the dense backend it bounds the size of the single amplitude vector directly. For the tensor-network backend it instead keeps entangled blocks small and delays merging them for as long as possible, which is what bounds the SVD cost and bond-dimension growth of future $CZ$ gates.

\section{Evaluation}\label{sec:eval}
In the following section we test the functionality of MBQuIDE for both performance and functional correctness.
\subsection{Performance}
\begin{figure}
    \centering
    \includegraphics[width=\linewidth]{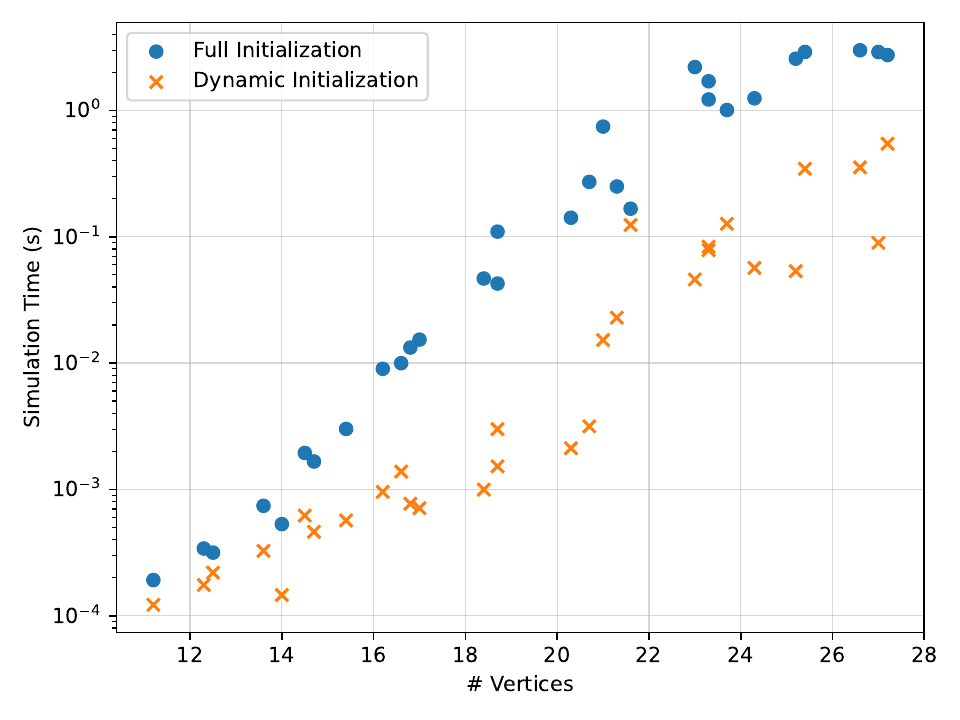}
    \caption{Simulation time as a function of graph size (number of vertices) for full and partial initialization strategies. While both approaches exhibit exponential growth, full initialization becomes infeasible for larger patterns, whereas partial initialization scales significantly more slowly and remains practical over the tested range.}
    \label{fig:simulation-plot}
\end{figure}
Profiling across the full MBQuIDE pipeline indicates that simulation is the dominant bottleneck. All other stages, including circuit transpilation, pattern simplification, and Pauli flow computation, contribute only negligibly to total runtime in practice. We therefore focus mainly on evaluating the performance of the simulator.

To evaluate the performance of our dynamic partial initialization strategy outlined in Section~\ref{subsec:dynamic}, we compare it with a full initialization baseline in which all qubits in a pattern are directly allocated to the state vector. 

We generated random quantum circuits using PyZX’s \cite{kissinger_pyzx_2020} \texttt{cliffordT} method with $5$ qubits. The $\text{CNOT}$ gate probability was set to $0.2$, while single-qubit gates were sampled uniformly from the set $\{\text{HSH},\text{T},\text{S}\}$. Circuit depth ranged from $5$ to $150$ in increments of $5$. Each circuit was translated into an MBQC pattern and subsequently simplified with the automated rewriting scheme from Section~\ref{subsec:automatic}. Simulation time was measured for both initialization strategies, averaging over $10$ independently sampled circuits at each depth. All benchmarks were conducted on a standard consumer laptop since MBQuIDE is intended as an easy-to-use standalone software.

Figure \ref{fig:simulation-plot} shows the resulting runtime comparison between full and partial initialization. As data is averaged over circuits with varying numbers of vertices, the corresponding points in the figure do not necessarily align with integer vertex counts.

Full initialization exhibits exponential growth in simulation time with respect to the number of vertices, quickly becoming infeasible beyond roughly 22 vertices. In fact, the standard full initialization method failed to complete simulations starting from a circuit depth of 100 due to excessive memory and runtime requirements. 

Partial initialization also exhibits exponential scaling in principle, but with a substantially smaller growth rate. This demonstrates that dynamic memory management significantly reduces the effective state vector size, enabling the simulation of patterns that would otherwise be intractable.

\begin{figure}
    \centering
    \includegraphics[width=\linewidth]{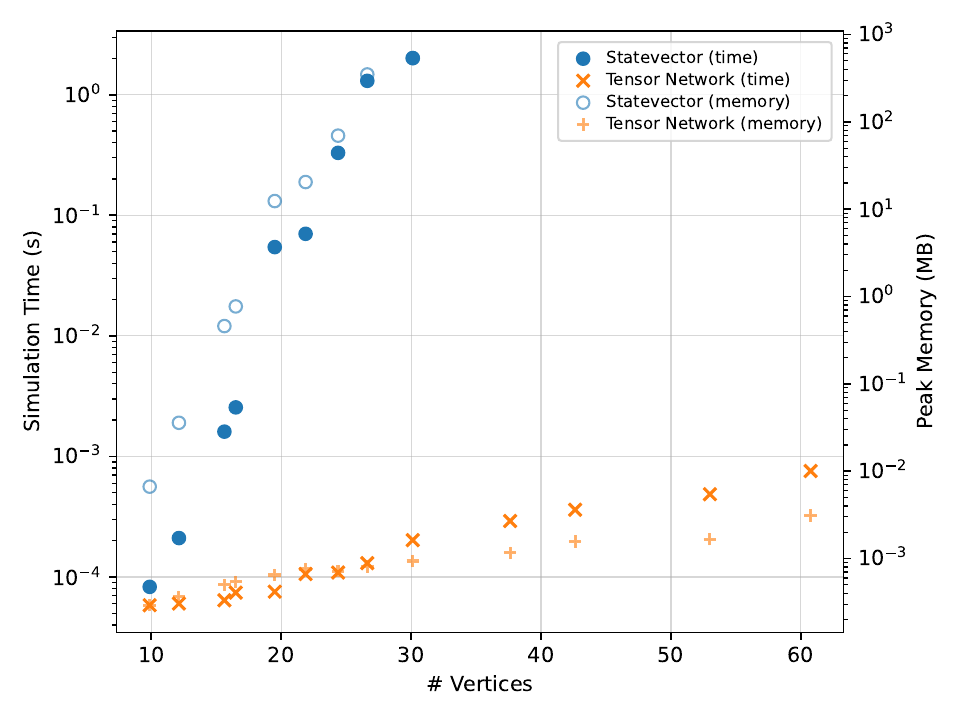}
    \caption{Simulation time (left axis, filled markers) and peak memory footprint (right axis, hollow markers) as a function of pattern size (number of vertices), for the dense state vector and tensor-network backends, both with dynamic allocation enabled. The MPS backend is faster and uses far less memory throughout the tested range.}
    \label{fig:sv-vs-tn}
\end{figure}

To evaluate the trade-off between the two simulator backends described in Section~\ref{sec:simulator}, we compare their simulation time and memory use directly, with dynamic allocation enabled on both.

We again generated random quantum circuits with the $\text{CNOT}$ gate probability set to $0.2$, this time varying both the number of qubits (from $4$ to $24$) and the circuit depth (from $10$ to $70$) together, so the resulting pattern size grows smoothly. Simulation time and peak memory were measured for both backends on the same simplified pattern, averaging over $8$ independently sampled circuits at each size; memory was measured directly rather than estimated, as the peak number of complex amplitudes each backend ever held at once during the run, the dense backend's single vector or the sum of the tensor-network backend's block site tensors.

Figure~\ref{fig:sv-vs-tn} shows the resulting comparison. Even at the smallest patterns we tested, around $10$ vertices, the tensor-network backend is already marginally faster, and the gap widens rapidly from there: by around $20$ vertices it is already two orders of magnitude faster, and by around $25$ vertices more than three orders of magnitude faster. The dense backend starts failing to complete the simulation beyond around $27$ vertices and fails consistently beyond around $30$, in both cases running out of memory; the tensor-network backend continued to scale up to the largest patterns we tested, around $60$ vertices. Its own simulation time still grows noticeably over this range, consistent with tensor-network simulation remaining exponential in the worst case, but with a far smaller growth rate for the sparsely entangled patterns that arise from quantum circuits.

The memory series on the right axis shows why: the dense backend's memory grows exponentially with pattern size, reaching several hundred megabytes by around $30$ vertices, which is what ultimately causes it to run out of memory. The tensor-network backend's memory use, by contrast, stays under roughly $3$KB across the entire tested range: for these sparsely entangled patterns, its blocks never need to grow large regardless of how many qubits the overall pattern contains. For this family of circuits, the tensor-network backend is therefore the better default choice almost throughout, and the dense backend's main remaining advantage is implementation simplicity rather than raw performance.

\begin{figure}
    \centering
    \includegraphics[width=\linewidth]{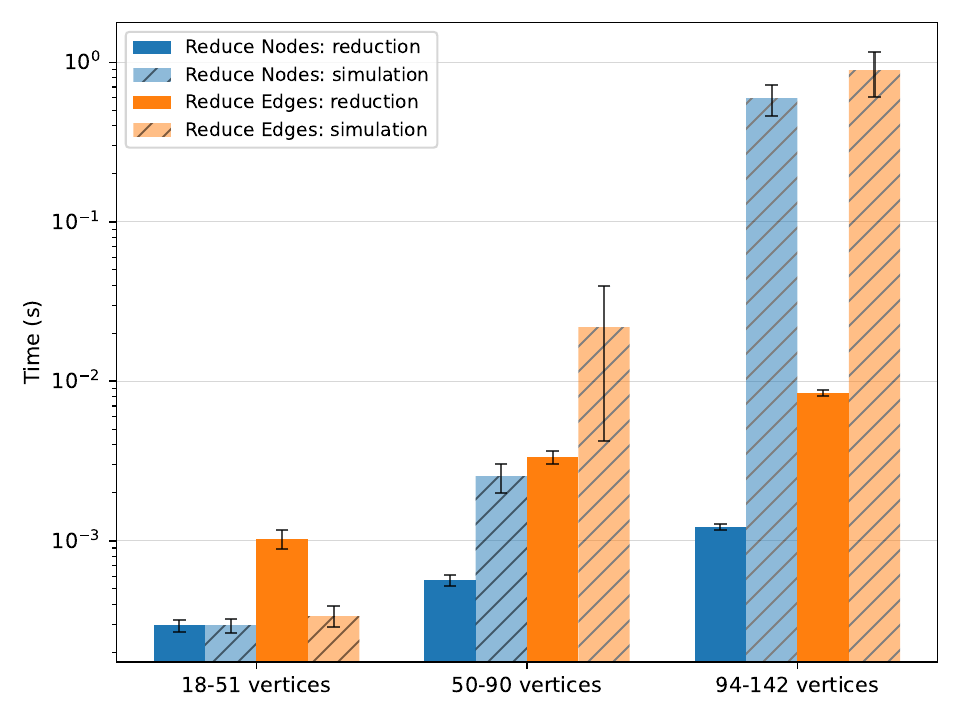}
    \caption{Reduction time and simulation time, shown separately, for the Reduce Nodes and Reduce Edges routines, pooled into three pattern-size bins (small, medium, large) of four grid points each. Each bar reflects $32$ repetitions; error bars show the standard error of the mean. Reduction cost is negligible for both routines once the pattern is large enough for simulation to dominate.}
    \label{fig:node-edge-time}
\end{figure}

To evaluate the trade-off between the two automatic simplification routines described in Section~\ref{subsec:automatic}, we compare Reduce Nodes and Reduce Edges on the same set of random circuits, each followed by simulation on the tensor-network backend.

We generated random circuits with both the $\text{CNOT}$ and $T$ gate probabilities set to $0.4$, to ensure enough non-Clifford content for Reduce Nodes to act on and enough connectivity for Reduce Edges to act on. Qubit count and circuit depth were again varied together, from $4$ qubits and depth $10$ up to $24$ qubits and depth $60$; beyond this point even the tensor-network backend consistently ran out of memory on our test machine. Reduction and simulation time were measured separately for both routines, over $8$ independently sampled circuits at each of twelve sizes.

Figure~\ref{fig:node-edge-time} breaks reduction time and simulation time apart for both routines. We pool neighboring sizes into three bins (small, medium, large). Reduce Edges' reduction cost is consistently and robustly higher than Reduce Nodes' across all three bins, growing from around $3$ to $4$ times as much at the smallest sizes (around $18$ to $51$ vertices), to around $6$ times at medium sizes (around $50$ to $90$ vertices), to around $7$ times at the largest sizes we tested (around $94$ to $142$ vertices); this reflects its greedy search over candidate neighbor subsets, which is inherently more expensive than Reduce Nodes' direct Clifford-vertex removal. At the largest sizes, both routines' reduction cost nonetheless stays under $10$ milliseconds, while simulation time reaches hundreds of milliseconds to around a second, so reduction cost itself is irrelevant to the end-to-end cost at this scale regardless of which routine is used.

The two routines' simulation times are harder to compare cleanly. At the smallest sizes they are statistically indistinguishable. At larger sizes, Reduce Edges' resulting pattern tends to simulate somewhat slower on average, but the error bars are wide, and the apparent gap varies considerably between independent runs of this same benchmark: in one run Reduce Edges came out comparable to Reduce Nodes at the largest sizes, in another almost four times slower. This instability is itself informative: it reflects how sensitive the tensor-network backend's cost is to the exact entanglement structure of the pattern being simulated (Section~\ref{subsec:dynamic}) rather than to vertex count alone, a property neither routine's greedy, purely count-based objective explicitly optimizes for.

\subsection{Testing Suite}
To ensure correctness of the backend's calculations and transformations, we implemented an extensive test suite using the C++ \texttt{doctest} library. Central to our validation strategy is the \texttt{compare_tensors} method from PyZX \cite{kissinger_pyzx_2020} checking two ZX-diagrams for equality. 

To support this, MBQuIDE implements a conversion from MBQC patterns to graph-like ZX-diagrams~\cite{duncan_graph-theoretic_2020}: A Z-spider is placed for each vertex and Hadamard edges are added according to the graph structure. Measurement basis and angle of each vertex are then encoded as measurement effects in the ZX-calculus formalism and attached to their respective Z-spider \cite{mcelvanney_flow-preserving_2023}, recovering a semantically equivalent graph-like ZX-diagram. 

Two MBQC patterns can thus be compared for equivalence by converting them to ZX-diagrams and checking tensor equivalence with PyZX. This can be used for instance to confirm that rewriting rules preserve the semantics of the pattern as expected. Beyond individual transformations, the test suite also covers the full end-to-end pipeline: Starting from a quantum circuit, converting it to an MBQC pattern, simulating the pattern, and verifying that the resulting output state matches the expected outcome of the original circuit up to global phase.

\section{Conclusion}\label{sec:conclusion}

With MBQuIDE, we presented an interactive editor for designing, manipulating, and simulating measurement patterns. The editor supports translations from quantum circuits to patterns, application of flow-preserving rewriting rules, automatic pattern simplification, Pauli flow computation, and a step-by-step simulation. By providing an interactive environment with visual feedback, it allows users to develop a concrete understanding of measurement-based quantum computing that would otherwise be difficult to grasp from formal definitions alone. Therefore MBQuIDE is intended to serve as both a practical research tool and an accessible entry point for those new to measurement-based quantum computing.

Several directions remain open for future work: MBQuIDE currently only simulates patterns with focused Pauli flow. While admitting Pauli flow on the labeled open graph is necessary for strong uniform stepwise determinism, it would be interesting to extend the editor towards simulating patterns without this property like for instance patterns implementing a ``reset'' operation (cf. ~\cite[Sec. II]{danos2006determinism}).
Also it would be interesting to visualize other types of flow like causal flow, gflow, or the recently introduced Shadow Pauli flow~\cite{mhalla2022shadow} as well as non-focused or non maximally delayed flows.

While MBQC in its foundation only works with single qubit measurements, one possible extension to our editor could also be the support of multi-qubit measurements such as for instance used in quantum error correction or fusion measurements from photonic quantum computing~\cite{bartolucci2023fusion}. 

Another area for improvement is the graph layout for rendering measurement patterns. While the current layer-based positioning correctly reflects the flow order, complex patterns naturally give rise to dense graphs with many long-range connections, leading to edge overlap with unrelated vertices. This can make it difficult to read the graph, as it becomes unclear whether an edge merely passes through a vertex or is actually connected to it. Developing a more sophisticated layout strategy would significantly improve the editor's visual clarity and make it easier to reason about larger patterns.

Finally, simulation remains the dominant performance bottleneck in the editor. The dense backend (Section~\ref{subsec:measurement}) scales exponentially with the number of qubits regardless of entanglement structure, and although the dynamic allocation strategy of Section~\ref{subsec:dynamic} substantially mitigates this, beyond a certain pattern size the state vector itself becomes too large to fit in memory and the time required to operate on it grows prohibitively. This motivated the tensor-network backend also implemented in MBQuIDE (Section~\ref{subsec:dynamic}), which avoids materializing the full state vector and instead scales with the size of the entanglement actually present in a pattern, matching the geometrically structured graph states that arise naturally in measurement-based quantum computing.

Several extensions to the simulator remain open. The tensor-network backend currently only runs in exact mode: bond-dimension truncation is implemented and tracked with a running fidelity estimate, but it is not yet exposed as a user-facing approximate-simulation setting, which could push the editor's practical qubit limit further still at the cost of some numerical accuracy. Likewise, which backend to use for a given pattern is currently a setting the caller sets explicitly (Section~\ref{subsec:dynamic}). An automatic choice informed by pattern size or live entanglement structure, calibrated from the benchmarks in Section~\ref{sec:eval}, would remove the need for users to reason about backends at all. Beyond the two backends already implemented, GPU-accelerated or distributed tensor contraction could push the practical simulation limit further still.
    
\section*{Acknowledgment} 
This work is supported by the German Federal Ministry of Education and Research (BMBF) under the funding program Quantum Technologies - From Basic Research to Market under contract number 13N16077.

\printbibliography
\end{document}